\documentclass[aps,prx,reprint,preprintnumbers,floatfix,superscriptaddress,amsmath,amssymb,longbibliography]{revtex4-2}

\usepackage[T1]{fontenc}
\ifdefined\pdfglyphtounicode
\InputIfFileExists{glyphtounicode-cmr.tex}{}{}
\fi
\usepackage{tikz}
\usepackage{graphicx}
\usepackage{booktabs}
\usepackage{microtype}
\usepackage{xcolor}
\usepackage{hyperref}
\definecolor{linkblue}{HTML}{174C66}
\hypersetup{colorlinks=true,linkcolor=linkblue,citecolor=linkblue,urlcolor=linkblue,
	pdftitle={Theory-improved simulation-based inference},
	pdfauthor={Vishal Ngairangbam and Michael Spannowsky}}
\newcommand{\E}{\mathbb E}

\newcommand{\GeV}{\,\mathrm{GeV}}
\newcommand{\MeV}{\,\mathrm{MeV}}
\newcommand{\itp}{Institute for Theoretical Physics, Karlsruhe Institute of Technology,
	Wolfgang-Gaede-Str.\ 1, 76131 Karlsruhe, Germany}
\newcommand{\iqmt}{Institute for Quantum Materials and Technologies,
	Karlsruhe Institute of Technology, Karlsruhe, Germany}
\definecolor{rust}{HTML}{B0401A}
\definecolor{teal}{HTML}{007969}

\newcommand{\Var}{\operatorname{Var}}
\begin{document}
	\title{Theory-Improved Simulation-Based Inference: \texorpdfstring{\\ }{}Calculate What You Can, Learn the Rest}
	\author{Vishal Ngairangbam}
	\email{vishal.ngairangbam@kit.edu}
	\affiliation{\itp}
	\affiliation{\iqmt}
	\author{Michael Spannowsky}
	\email{michael.spannowsky@kit.edu}
	\affiliation{\itp}
	\affiliation{\iqmt}
	\preprint{KA-TP-48-2026}
	\begin{abstract}
		Simulation-based inference uses simulated experiments to determine which values of a model's parameters are consistent with measured data. A neural network may learn the combined effect of several physical processes and the detector response. Improving the calculation of one process can then require new simulations and retraining. We develop a theory-improved version of simulation-based inference (TI-SBI), where the physical quantities linking successive simulation stages guide what the model learns. We construct the likelihood by calculating how often a state occurs and learning the response to it, or by using control measurements to correct predicted transition probabilities. Where controls distinguish these contributions, we can test them separately and reuse valid calibrations without retraining the entire model. In simulated Higgs production we predict how changes to quark radiation and fragmentation together shift the inferred production rate. By training a network to predict the response from three properties of the parton shower, we can revise the radiation calculation without retraining. Averaging over the original radiation patterns gives the wrong sign. In a reduced model, changes to radiation and fragmentation amplify the effect of a revised detector calibration on a Higgs coupling. For gravitational waves injected into measured noise, data compression determines whether a more detailed waveform improves our estimate of a binary's orientation. Across different fields, TI-SBI could allow advances in theory and calibration to improve measurements and searches long after data taking ends.
	\end{abstract}
	\maketitle
	\section{Introduction}
	\label{sec:introduction}
	
	Simulation-based inference (SBI) uses our ability to simulate an experiment to infer the parameters of a physical model from observations \cite{CranmerSBI}. Applications range from extracting cosmological information from gravitational lensing maps to inferring the properties of coalescing black holes and relating neuronal activity to the conductances of individual ion channels \cite{JeffreyDES,DaxDingo,GoncalvesDynamics}. In each case we can simulate data in considerable detail even when a direct calculation of their probability is prohibitively expensive.

	Consider a particle collision in which a quark radiates an energetic gluon. The radiation can change which jets we reconstruct and whether we accept the event. The production rate we infer from the accepted sample therefore depends on how often the quark radiates. A network trained to predict the accepted fraction can reproduce it exactly while leaving the efficiencies for events with and without radiation undetermined. If a better calculation of the radiation rate becomes available years later, we need precisely these efficiencies to predict how the accepted fraction changes.
	
	In theory-improved SBI (TI-SBI) we use the physics of the simulation to decide what to learn. By retaining the state of the radiating quarks and gluons we can train a model to predict the acceptance for a given state. The calculation supplies the frequency of each state. If the new calculation changes only these frequencies, we can predict the new acceptance without retraining the model, provided the original calibration covers the states now populated. We develop this idea along the simulation chain, so that theoretical calculations and experimental calibrations at successive stages can be improved separately and their joint effect evaluated on the original observations.
	
	\begin{figure*}[t]
		\centering
		\includegraphics[width=\textwidth]{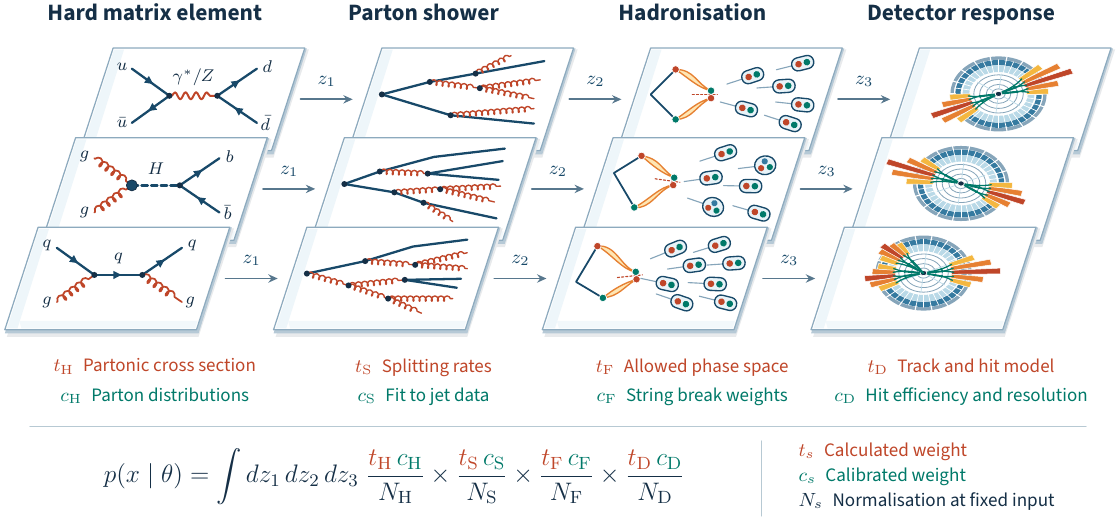}
		\caption{One possible combination of calculation and calibration in proton collisions. Each row sketches a different collision. The hard state \(z_1\) initiates a shower. The partons and colour connections in \(z_2\) guide the formation of hadrons \(z_3\), which leave signals \(x\) in the detector. For a fixed observation \(x\) we integrate over all compatible histories. Each fraction is normalised at its own input, as in Eq.~\eqref{eq:stageweights}. A new shower calculation changes the weights of the hadronic states reaching the same detector.}
		\label{fig:colliderpaths}
	\end{figure*}
	
	The simulation generates a sequence of states \(z_{1:s}=(z_1,\ldots,z_s)\) up to stage \(s\) and ultimately an observation \(x\). At given parameters \(\theta\) the chain rule gives the exact factorisation
	\begin{align}
		p(x,z_{1:n}\mid\theta)
		&=p(z_1\mid\theta)
		\prod_{s=2}^{n}p(z_s\mid z_{1:s-1},\theta)
		\nonumber\\[-2pt]
		&\quad{}\times p(x\mid z_{1:n},\theta).
		\label{eq:simchain}
	\end{align}
	A separation of physical scales often allows a simpler description. If \(z_s\) retains all the information about the past needed to predict the next step, the evolution is Markovian in these states. Taking this approximation and assuming for illustration that \(\theta\) enters only through the initial state, we obtain
	\begin{align}
		p(x\mid\theta)&\simeq\int dz_{1:n}\,p(z_1\mid\theta)
		\nonumber\\[-2pt]
		&\quad{}\times\prod_{s=2}^{n}p(z_s\mid z_{s-1})\,p(x\mid z_n).
		\label{eq:simmarkov}
	\end{align}
	The integral includes sums over discrete alternatives. A parameter that also affects a later transition must remain an argument of that transition.
	
	In a collision, energetic quarks and gluons radiate in a parton shower and form hadrons at lower energies. The hadrons and their decay products leave signals in the detector. The integrand in Eq.~\eqref{eq:simmarkov} then has the schematic form \cite{BrehmerMorphing}
	\begin{equation*}
		\underbrace{p(z_1\mid\theta)}_{\text{hard process}}\,
		\underbrace{p(z_2\mid z_1)}_{\text{parton shower}}\,
		\underbrace{p(z_3\mid z_2)}_{\text{hadronisation}}\,
		\underbrace{p(x\mid z_3)}_{\text{detector}} .
	\end{equation*}
	Each state must carry forward any information still needed downstream. For example, two sets of partons with identical momenta but different colour connections can form different distributions of hadrons.
	
	We can calculate the distribution of partons at the end of the shower and learn how often each configuration passes the selection. This choice groups hadronisation and detection into a single response. To improve either process separately, we can retain the hadronic state as well. Figure~\ref{fig:colliderpaths} illustrates how we can also combine calculation and calibration \emph{within each transition}. In proton collisions we weight a partonic cross section with parton distributions extracted from data \cite{NNPDF}. Jet measurements could constrain a correction to a calculated branching rate, changing both emission and no-emission probabilities \cite{MrennaShower}. Conservation laws restrict which hadrons can form, while data inform their relative abundances. In the detector, a calculated trajectory predicts where a particle crosses a layer. Calibration tracks tell us how often we miss the hit and how far its measured position scatters about the crossing.
	
	The matrix element method \cite{KondoDynamical,DalitzGoldsteinTop} folds a hard cross section with the response to the hard partons \cite{DZeroTopLikelihood,CranmerPlehn,MadWeight,MEMSymmetries}. Extensions include next-to-leading order calculations \cite{CampbellMEMNLO,MartiniMEMNLO,SingleTopNLO,SingleTopNLOFull,POWHEGMEM} and maximisation of the integrand for event classification \cite{MEMInvisible}. Neural implementations learn the transfer function from simulation \cite{TwoNetworksMEM}. In Eqs.~(7)--(15) of Ref.~\cite{HeimelMEM}, both the acceptance and the distribution of selected events are conditioned on the hard kinematics. This permits changes to hard couplings at fixed response \cite{BrehmerMorphing}. A change to radiation can alter the response itself \cite{MEMRadiation,WilliamsNLOWeights}. Heimel et al.\ test this dependence by training with \textsc{Pythia} and evaluating on \textsc{Herwig} events \cite[Appendix~C]{HeimelMEM}.
	
	Individual radiation histories enter shower and event deconstruction \cite{SoperShower,SoperEvent,HiggsBottomDeconstruction,QuarkGluonDeconstruction} and \textsc{Hytrees} \cite{Hytrees}. For binary trees one can sum over histories by reusing common subtrees \cite{Macaluso}. Alternatively, a network can search for the most likely history \cite{NgairangbamSearch}. Within hadronisation, \textsc{Homer} infers weights for individual string breaks from simulated event observables \cite{HomerShowers}.
	
	One can also refine a trained model by combining separately learned changes in the observed distributions, subject to the factorisation conditions of Ref.~\cite[Secs.~6.2--6.4]{SchoefbeckRefinable}. We combine the contributions at fixed intermediate states, before averaging over them. A new shower calculation can therefore amplify the effect of a detector correction by increasing the frequency of the states to which it applies. Conversely, if a calibration has compensated for missing radiation, keeping it unchanged could count the same contribution twice.
	
	We test both constructions in associated Higgs production. Measurements of hadronic \(Z\) decays constrain the parton shower and fragmentation models in \textsc{Pythia}. From separate simulations we predict how revising both processes changes the inferred Higgs production rate. By training networks with and without information about the partons entering hadronisation, we can identify what allows us to reuse a calibration when the shower calculation changes. In a reduced description, simulated controls allow us to fit corrections within two successive transitions and trace their joint effect on a Higgs coupling.
	
	\begin{figure*}[t]
		\centering
		\includegraphics[width=\textwidth]{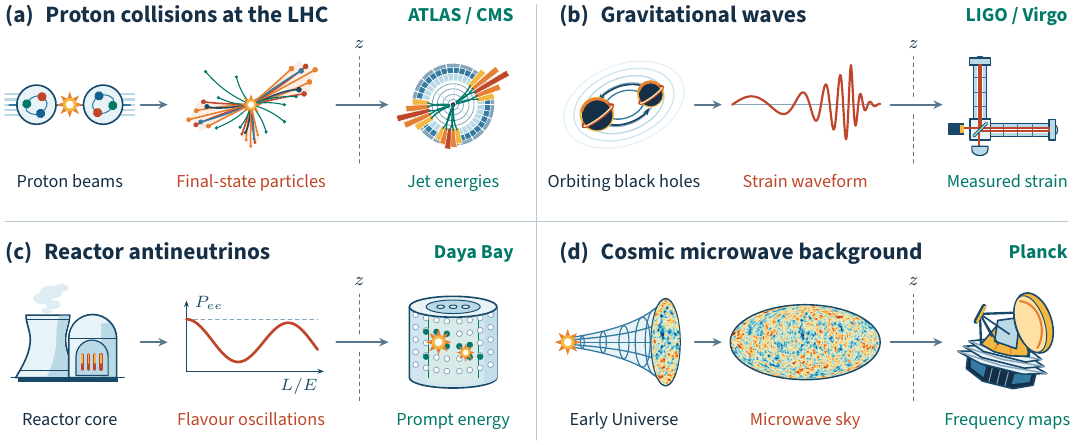}
		\caption{Possible applications of TI-SBI. The dashed lines mark possible choices of the state \(z\) passed to a calibrated response. These include (a) the particles reaching a collider detector, (b) the strain in the absence of noise, (c) energy deposits from an antineutrino interaction and (d) the microwave sky including foregrounds. The enlarged vertical scale in (c) shows how the electron antineutrino survival probability \(P_{ee}\) varies with baseline divided by energy \cite{DayaBayOscillation}. The drawings are schematic and the sky is synthetic.}
		\label{fig:physicsexamples}
	\end{figure*}
	
	The choice of state depends on the measurement (Fig.~\ref{fig:physicsexamples}). For a black hole merger it can be the strain before detector noise is added. A new waveform calculation changes this strain while leaving the measured noise distribution available for reuse. In reactor neutrino experiments it can be the energy deposited after an interaction \cite{DayaBayOscillation,DayaBayResponse}, and in microwave astronomy the sky seen by a telescope with independently calibrated gains \cite{PlanckHFI}. In gravitational lensing we can learn the source distribution from galaxy images before calculating light deflection \cite{ChianeseLensing}. In atmospheric neutrino measurements, the effective target mass enters the detection probability alongside the interaction cross section \cite{IceCubeStages}.
	
	Even when we can predict the effect of a revised calculation, the observations preserved for the original analysis may no longer reveal it \cite{RobertABC,HeavensFuture}. Section~\ref{sec:construction} develops TI-SBI and establishes the conditions for reusing a calibration and preserving sensitivity to new predictions. Controlled physical systems reveal how these conditions can fail (Sec.~\ref{sec:toys}). In Sec.~\ref{sec:applications} we follow the consequences for Higgs and \(W\) boson measurements and for gravitational waves injected into measured noise. We draw our conclusions in Sec.~\ref{sec:conclusions}.
	
	\section{Theory-improved likelihoods}
	\label{sec:construction}
	
	We first identify the processes we wish to vary independently and the measurements that allow us to calibrate them (Sec.~\ref{sec:separation}). We can then construct the likelihood and test which calibrations remain valid when a calculation changes (Sec.~\ref{sec:prior}). In planning what to keep for future analyses we face two further decisions. We need enough information from the simulation to \emph{predict} the effect of a revision (Sec.~\ref{sec:width}) and enough from the observations to \emph{detect} it (Sec.~\ref{sec:compression}).
	
	\subsection{Separating theory from experimental calibration}
	\label{sec:separation}
	
	We work backwards from the measurement. For each process we wish to vary independently, we identify the physical quantities through which it affects the observables. These quantities define a candidate state in Eq.~\eqref{eq:simmarkov}. If two histories leading to this state give different distributions of readings, changing their relative abundance can invalidate the response we have learnt \cite{DarkSideBayesian}.
	
	For instance, to vary a production coupling we may learn the response to the particles produced in the hard interaction. This response already averages over the radiation they emit. To vary the radiation independently we can retain the state after the shower and learn the response to that state instead \cite{ReicheltAngularities}. We encounter the same choice in particle transport (Sec.~\ref{sec:ring}).
	
	Resolving more stages requires more detailed simulation records, and each extra variable can increase the amount of data needed for calibration. By \emph{calibration} we mean fitting a response or correction to labelled simulations or control measurements. The former tell us how a simulator behaves at fixed state. The latter can reveal and constrain departures from that description in the experiment.
	
	Suppose calculation \(i\) predicts a distribution \(T_i\) of states \(z\) and calibration \(j\) supplies the response \(D_j\). If fixing \(z\) and the experimental conditions \(a\) makes the response independent of \(i\) and \(\theta\), the likelihood of observing \(x\) is
	\begin{equation}
		p_{ij}(x\mid\theta,a)=
		\int \underbrace{D_j(x\mid z,a)}_{\text{calibrated response}}\,
		\underbrace{T_i(dz\mid\theta,a)}_{\text{calculated state law}} .
		\label{eq:fold}
	\end{equation}
	The states must represent mutually exclusive alternatives, so we add interfering amplitudes before forming probabilities (Sec.~\ref{sec:scattering}). For discrete states the integral is a sum. For continuous states with density \(f_i\) we have \(T_i(dz\mid\theta,a)=f_i(z\mid\theta,a)\,dz\). A hat denotes an estimate from data or simulation.
	
	Often we can generate states without being able to evaluate their density. For each trial \(\theta\) we run the simulation as far as the chosen state and draw \(M\) independent samples \(z_m\) from \(T_i(\cdot\mid\theta,a)\). For a measured \(x\) we evaluate the same calibrated response at each of these states and average \cite{VandegarNeuralEB},
	\[
	\widehat p_{ij}(x\mid\theta,a)
	=\frac{1}{M}\sum_{m=1}^M\widehat D_j(x\mid z_m,a).
	\]
	In a collider simulation we can thus stop at the end of the parton shower if we have learnt the response to the outgoing partons. Increasing \(M\) reduces the sampling error in this average. An error in the response itself persists.
	
	Although the state is hidden in the measurement, we may know it for every calibration trial. From pairs of states and readings we fit \(D_j\) by maximising the conditional likelihood. For discrete outcomes we can estimate the probabilities from relative frequencies or train a network to predict them from the state (Sec.~\ref{sec:zh}). For continuous readings the network can predict the parameters of a normalised density (Sec.~\ref{sec:tracking}). In the calibration sample we can oversample rare states, provided the readings at each state remain representative. The distribution \(T_i\) supplies the physical weights in the measurement.
	
	Accepted events alone give the selected shape. To predict an event rate we also need the acceptance at each input, which we can measure by recording failures as well as successes \cite{MandelSelection,HeimelMEM}. When only the distribution of inputs is known, we average the response over it before fitting the control data, accounting for selection.
	
	Where theory predicts relative frequencies we can calibrate a correction \emph{within} the transition. At stage \(s\) we multiply the calculated weight \(t_s(v\mid u)\) for outcome \(v\) at input \(u\) by a fitted correction \(c_s\) and normalise at each input (Fig.~\ref{fig:colliderpaths}),
	\begin{align}
		K_s(v\mid u)&=\frac{t_s(v\mid u)\,c_s(v,u)}{N_s(u)},\nonumber\\
		N_s(u)&=\int t_s(v'\mid u)\,c_s(v',u)\,dv'.
		\label{eq:stageweights}
	\end{align}
	The weights must be nonnegative with \(0<N_s(u)<\infty\). Signed integration weights cannot serve directly as probabilities. Any calibrated density covered by the calculation admits this representation, since we can take \(c_s\propto K_s^{\rm cal}/t_s\) where \(t_s>0\). Multiplying \(t_s\) and dividing \(c_s\) by the same positive function leaves \(K_s\) unchanged. Even with the calculation specified, the data can determine at most ratios of corrections at fixed input.
	
	For observed transitions we fit these ratios with Eq.~\eqref{eq:stageweights}. For hidden transitions we follow each possible outcome through the simulation to identify a control observable whose distribution differs between outcomes (Sec.~\ref{sec:zhstages}). If two corrections can compensate one another in every control, separating them requires another measurement or a physical assumption. A control shared by several stages enters the joint likelihood once, preserving the correlations it induces.
	
	For example, at the end of the shower in Fig.~\ref{fig:colliderpaths} we obtain both factors in Eq.~\eqref{eq:fold} from transitions of the form~\eqref{eq:stageweights}. At fixed experimental conditions, shower model \(i\) and hadronisation model \(j\) give
	\begin{align*}
		f_i(z_2\mid\theta)&=\int K_{\rm H}(z_1\mid\theta)\,K_{\rm S}^{(i)}(z_2\mid z_1)\,dz_1,\\
		D_j(x\mid z_2)&=\int K_{\rm F}^{(j)}(z_3\mid z_2)\,K_{\rm D}(x\mid z_3)\,dz_3.
	\end{align*}
	Either factor can include calculated and calibrated inputs. In proton collisions \(f_i\) includes fitted parton distributions. To revise detector calibration independently of hadronisation we retain \(z_3\) and fit \(K_{\rm D}\) at fixed hadronic state before integrating.
	
	A correction inferred this way may compensate for an error in the original calculation. If two outcomes have equal predicted probabilities but occur in the ratio \(3:1\) in the controls, the fit multiplies the odds by three. If a revised calculation already predicts the observed ratio, retaining the correction would give \(9:1\).
	
	\subsection{Theory and calibration after training}
	\label{sec:prior}
	
	After revising the weights and normalisation in Eq.~\eqref{eq:stageweights}, we compare the states now populated with those covered by the calibration. New paths to familiar states need cause no difficulty (Sec.~\ref{sec:ring}). If the revision populates states outside the calibrated range, we must extend the calibration or restrict the prediction.
	
	Within the calibrated range we vary the earlier dynamics and compare the distributions of readings at fixed \(z,a\). A discrepancy suggests that some property of the earlier history still influences the readings. We can include it in the state and repeat the test (Sec.~\ref{sec:tracking}). To judge whether the test is sufficiently sensitive, we can vary the response within the uncertainties of the comparison, repeat the fit and compare the resulting shifts with the precision we require of the measurement.
	
	For a fitted correction we test the revised prediction against independent controls \emph{before} refitting. Otherwise the fit may absorb the very change we wish to test. If the prediction deteriorates, a further control isolating the new contribution can help establish whether the original correction already included it.
	
	Even when we can revise two ingredients separately, their effects on the measurement need not add. Write \(0\) and \(1\) for the original and revised choices in Eq.~\eqref{eq:fold}. At fixed \(\theta,a\), the part of the joint change missed by adding the two separate changes is
	\begin{equation}
		\begin{aligned}
			&p_{11}(x)-p_{10}(x)-p_{01}(x)+p_{00}(x)\\
			&\quad=\int [D_1(x\mid z)-D_0(x\mid z)]\\[-2pt]
			&\qquad\qquad{}\times [T_1(dz)-T_0(dz)] .
		\end{aligned}
		\label{eq:jointchange}
	\end{equation}
	For a selection, the integrand weights the change in efficiency by the change in the population of each state. A detector correction can therefore have a larger effect after a shower revision even though the correction at each state is unchanged (Sec.~\ref{sec:zhstages}). We combine the contributions before fitting the observations.
	
	A network used to propose simulation histories \cite{Baydin} or source parameters \cite{DingoIS} has a different role. With adequate coverage and correct importance weights it affects the sampling variance while preserving the integral \cite{MullerNIS}. A learned response enters the integral itself. When the original simulation covers the revised histories, the observable likelihood ratio is an average of their weights at fixed observation \cite{BrehmerGold,BrehmerMorphing}. A network trained on that average need not retain the separate weights.
	
	In a rate measurement we also need the expected number of signal events \(S\) before selection. Suppose we observe \(n_b\) events in each of several disjoint selected bins and expect a background \(B_b\). For independent Poisson signal and background processes the mean count in bin \(b\) is
	\[
	\lambda_b(\theta,\nu)=S(\theta,\nu)\,
	p_{ij}(b\mid\theta,\nu)+B_b(\nu).
	\]
	Here we suppress the fixed conditions \(a\) and display the uncertain calibration parameters \(\nu\). The probabilities in Eq.~\eqref{eq:fold} include rejection, so their sum over the selected bins gives the acceptance. With independent control data constraining \(\nu\) we fit the likelihood
	\[
	L(\theta,\nu)=L_{\rm ctrl}(\nu)
	\prod_{b\,\mathrm{selected}}\mathrm{Pois}(n_b\mid\lambda_b).
	\]
	We can profile over \(\nu\) or integrate over it with a specified prior. Varying each calibration parameter in every contribution it affects preserves correlations between stages. Conditioning on the observed total retains the bin fractions \(\lambda_b/\sum_{b'}\lambda_{b'}\) and discards the rate information (Sec.~\ref{sec:widthtest}).
	
	At fixed response the same coefficients weight the production rates and observed intensities \cite{BrehmerMorphing,AdvancingSBI,ATLASImplementation,ATLASOffShell},
	\begin{equation}
		\lambda(x\mid\theta)=\sum_\ell \alpha_\ell(\theta)\lambda_\ell(x).
		\label{eq:components}
	\end{equation}
	Keeping the component intensities, including their normalisations, suffices to vary the coefficients. To revise the distribution \emph{within} a component we can retain simulated states paired with their readings \cite{GainerReuse}, a binned response \cite{KochResponse,Gaertner,BelleReinterpret} or a conditional density \cite{TwoNetworksMEM,HeimelMEM}. Any dependence of the response itself on the parameters must also be retained \cite{HybridSBI,HybridGalaxies}.
	
	Analyses of neutrino oscillations \cite{NeutrinoFlows}, supernova distances \cite{SNSelection,FlowSN,FlowSNTwo} and gravitational waves \cite{LeginSLIC,EmmaRNLE} keep a physical prediction explicit in this way. Within an event generator one can reweight individual shower or fragmentation trials \cite{MrennaShower,BierlichFragmentation}.
	
	In designing an analysis we therefore work back from a plausible revision to the state we need to record. We calibrate the response at fixed state and reserve independent data to test it. Before accepting a revision we check that the new states are covered, test the prediction with the calibration held fixed and propagate the allowed variations through the fit. The precision sought on \(\theta\) sets the tolerance for any residual bias. If the test fails, we can refine the state or recalibrate the affected transition.
	
	\subsection{Recovering a prediction from earlier likelihoods}
	\label{sec:width}
	
	Once we have averaged over simulated states, we may know only the predictions for a set of earlier calculations. At fixed response \(D\), the observation density \(p_f(x)=\int D(x\mid z)f(z)\,dz\) depends linearly on the state density \(f\). We can therefore recover some new predictions even if the response itself is no longer available.
	
	If \(q=\sum_\ell\gamma_\ell f_\ell\) is a new state density, then \(p_q=\sum_\ell\gamma_\ell p_{f_\ell}\). The coefficients \(\gamma_\ell\) sum to one, may have either sign and generally differ from the rate coefficients \(\alpha_\ell\) in Eq.~\eqref{eq:components}. Since acceptances can differ, we combine selected rates before normalising the shape.
	
	A new calculation outside this family can probe features of the response that none of the earlier predictions constrained. For a binary selection, two efficiencies giving identical pass rates for every \(f_\ell\) differ by a function \(\delta\) with \(|\delta|\leq1\) and \(\int f_\ell\delta\,dz=0\). Conversely, the efficiencies \((1\pm\delta)/2\) realise any such difference. A standard result in optimal recovery \cite{DeVore}, using the distance formula in \(L^1\) \cite[Sec.~5.8, Theorem~1]{LuenbergerVectorSpace}, gives the largest possible difference in the revised pass rates,
	\begin{equation}
		\Omega(q)=\inf_{\tilde q\in V}\int|q(z)-\tilde q(z)|\,dz,
		\label{eq:width}
	\end{equation}
	where \(V\) contains all linear combinations of the original densities and their limits in \(L^1\). Thus the earlier predictions determine the revised likelihood for every response precisely when we can approximate \(q\) arbitrarily well in this way. Recovering the entire efficiency requires a stronger condition (Appendix~\ref{app:proof}).
	
	Equation~\eqref{eq:width} leaves the common pass rates free. Specifying them can narrow the range. Any remaining ambiguity persists even with unlimited statistics \cite{ImbensManski,KaidoProjection}.
	
	If the original pass rates agree only to within \(\epsilon_\ell\), each approximation \(\tilde q=\sum_\ell \gamma_\ell f_\ell\) bounds the revised difference by \(\|q-\tilde q\|_1+\sum_\ell |\gamma_\ell|\epsilon_\ell\). Large coefficients can thus amplify small errors \cite{EttehadFoucart}.
	
	Before discarding simulated states we can thus check how well combinations of the original densities approximate the revisions we envisage. For instance, a combination of measured neutrino fluxes can approximate a desired incident spectrum \cite{nuPRISM}. Sections~\ref{sec:scattering} and~\ref{sec:widthtest} illustrate the limits of reconstruction for a new partial wave and a change in the \(W\) width.
	
	\begin{figure*}[t]
		\centering
		\includegraphics[width=\textwidth]{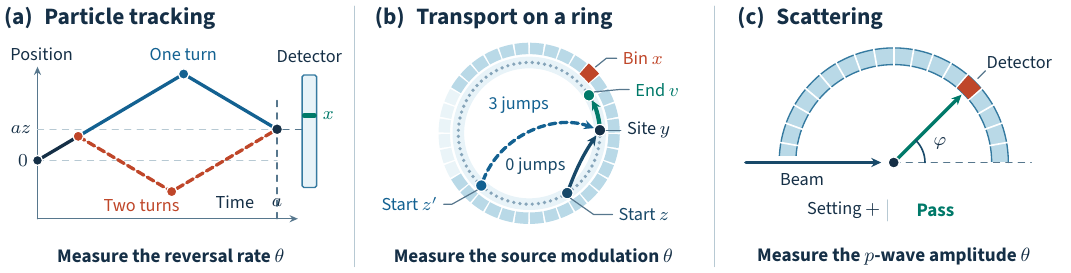}
		\caption{Three simulated measurements. (a) At time \(a\) both paths end at \(az\). The position detector records a single noisy reading \(x\). (b) Particles from \(z\) and \(z'\) reach the same site \(y\) on the ring. The green arrow shows one possible move to \(v\), and the highlighted bin \(x\) is the detector reading. (c) The scattering angle \(\varphi\) affects the probability of passing the selection. We record the detector setting and the decision.}
		\label{fig:controlled}
	\end{figure*}
	
	\subsection{Preserving sensitivity to theoretical revisions}
	\label{sec:compression}
	
	Even when we can calculate a revised prediction, we may have discarded the information needed to distinguish it from the original one. A \emph{summary} \(Y=C(X)\) consists of quantities derived from the full observation \(X\) and used in its place for inference. It preserves our ability to distinguish two predictions precisely when their likelihood ratio can be recovered from \(Y\) alone. For instance, a selection decision may suffice in the original theory, while a new interaction reveals itself through differences between detector settings (Sec.~\ref{sec:scattering}).
	
	We write \(p_f^X=p_f\) and \(p_f^Y\) for the distributions of \(X\) and \(Y\) predicted from \(f\). If the revised state density \(q\) assigns no probability to sets excluded by the reference density \(h\) (written \(q\ll h\)), we can reweight the states by \(w(z)=q(z)/h(z)\) \cite{AndreassenDCTR,CMSDCTR}. At fixed response, the likelihood ratio is the mean of this weight over the possible states \(Z\) given \(X\) in the reference model,
	\begin{equation}
		R_q^X(X)=\frac{p_q^X(X)}{p_h^X(X)}=\E_h[w(Z)\mid X].
		\label{eq:moment}
	\end{equation}
	For the summary we average again over observations with the same \(Y\),
	\[
	R_q^Y(Y)=\frac{p_q^Y(Y)}{p_h^Y(Y)}=\E_h[R_q^X(X)\mid Y].
	\]
	This step requires coverage only at the level of observations. If \(R_q^X\) has finite second moment under the reference model, the loss in discrimination, measured by \(\chi^2(P,Q)=\E_Q[(dP/dQ-1)^2]\), is
	\begin{align}
		&\chi^2(p_q^X,p_h^X)-\chi^2(p_q^Y,p_h^Y)\nonumber\\
		&\hspace{1.5cm}=\E_h\!\left[\Var_h(R_q^X(X)\mid Y)\right].
		\label{eq:compress}
	\end{align}
	Compression loses information when it groups observations with different likelihood ratios. If \(R_q^X(X)=1\) almost surely, even the full observation cannot distinguish the predictions.
	
	For one revision we can retain its likelihood ratio. For linear combinations of a finite set of weights, their conditional means in Eq.~\eqref{eq:moment} suffice. At fixed response, a summary preserves sensitivity to \emph{all} state distributions covered by \(h\) precisely when it preserves the conditional distribution of the state (Appendix~\ref{app:proof}),
	\begin{equation}
		\Pr_h(Z\in\cdot\mid X)=\Pr_h(Z\in\cdot\mid Y)
		\quad\text{almost surely}.
		\label{eq:posterior}
	\end{equation}
	A new calibration generally changes this conditional distribution.
	
	We can therefore test proposed summaries against plausible revisions while the full observations are available. Additional calibration data can resolve an ambiguity in Eq.~\eqref{eq:width}. No improvement in calibration can restore a gravitational-wave harmonic lost in projecting the measured strain (Sec.~\ref{sec:waves}).
	
	\section{Conditions for reusing a calibrated likelihood}
	\label{sec:toys}
	
	A likelihood can describe an experiment accurately and still give a biased measurement when we improve the theory. In tracking, a detector calibration can inherit a dependence on the dynamics we wish to revise (Sec.~\ref{sec:tracking}). In transport, a fitted correction may already account for the missing physics (Sec.~\ref{sec:ring}). In scattering, we can predict the effect of a revision exactly and yet discard the information needed to observe it (Sec.~\ref{sec:scattering}). Systems with known likelihoods allow us to isolate each cause and test how to remedy it.
	
	\begin{figure*}[t]
		\centering
		\includegraphics[width=.92\textwidth]{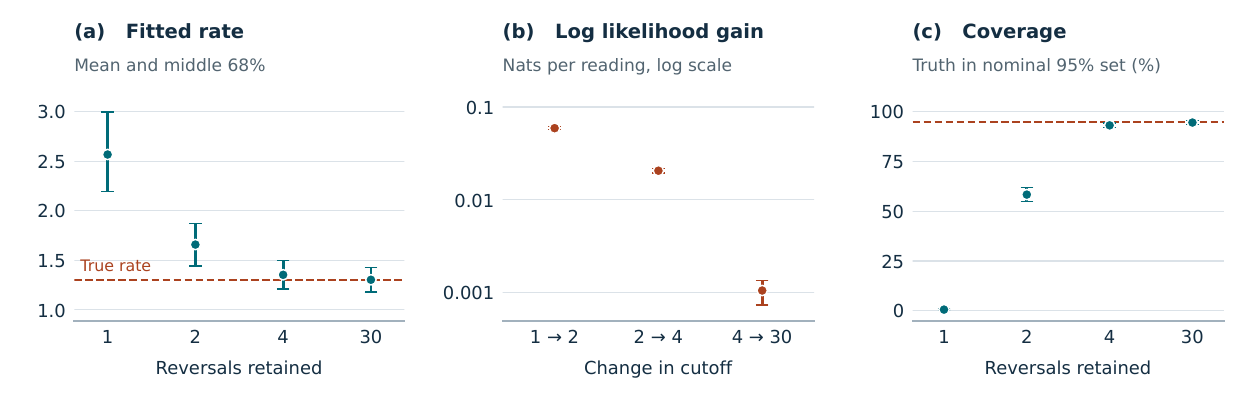}
		\caption{Fitting the reversal rate as we include more turns in the calculation. We train five neural networks independently on simulated detector readings and keep each fixed across all four calculations. (a) Mean and central \(68\%\) of the estimates from the same 2,000 experiments of 250 readings. (b) Gain in log likelihood per reading between successive calculations at the true rate, evaluated on 50,000 independent readings. (c) Coverage of \(95\%\) confidence sets calibrated separately for each model. Bars in (b) and (c) give paired \(95\%\) bootstrap intervals (Appendix~\ref{app:toy_experiments}).}
		\label{fig:updates}
	\end{figure*}
	
	\subsection{Retaining the physical information needed for calibration}
	\label{sec:tracking}
	
	A calibration at a given position and time can be reused if the distribution of readings there is independent of how the particle arrived. In Fig.~\ref{fig:controlled}(a) two particles arrive together, one after a single turn and the other after two. If the detector responds differently to the two paths, a change in their relative abundance can invalidate the calibration even though the apparatus is unaltered.
	
	Each particle starts at the origin and moves to the right at unit speed, reversing direction randomly at rate \(\theta\). We infer \(\theta\) from a single noisy position reading \(x\) per particle at known time \(a\). In our first model the response depends only on the final position \(az\) and time \(a\). Most readings cluster around the true position, while a small fraction have a systematic offset and a larger spread.
	
	To describe both populations we train a neural network on simulated readings. Given the true position \(az\), the time \(a\) and the scaled position \(z\), the network predicts the means, widths and relative weights of two Gaussians. We fit this mixture density \(\widehat D_j(x\mid z,a)\) by maximising the conditional likelihood of the readings. For calibration we draw \(z\) independently of \(\theta\), sampling uniformly across \([-1,1]\) with additional readings at \(z=1\), the endpoint for particles that never turn (Appendix~\ref{app:tracking}).
	
	In the measurement the true position is unknown. For each trial rate \(\theta\) we therefore average the trained density at the observed \(x\) over the calculated distribution \(T_i\) of positions for paths with at most \(i\) turns. Increasing \(i\) changes the weight assigned to each position while leaving the trained network fixed.
	
	For \(i=1\) a particle either reaches \(z=1\) without turning or turns once. In the latter case the turn time is uniform between \(0\) and \(a\), so \(z\) is uniform between \(-1\) and \(1\). The Poisson probabilities for these alternatives are in the ratio \(1:\theta a\), so Eq.~\eqref{eq:fold} gives
	\[
	\widehat p_{1j}(x\mid\theta,a)=
	\frac{\widehat D_j(x\mid 1,a)+
		\frac{\theta a}{2}\int_{-1}^{1}\widehat D_j(x\mid z,a)\,dz}
	{1+\theta a}.
	\]
	Excluding paths with more turns overestimates the fraction reaching \(z=1\). At \(\theta=1.3\) and \(a=2\) the prediction is \(1/(1+\theta a)=27.8\%\), whereas only \(e^{-\theta a}=7.4\%\) reach this point in unrestricted motion. The fit raises the reversal rate to reduce the excess. As we include more turns, this bias recedes and coverage of nominal \(95\%\) confidence sets rises from about \(0.6\%\) to \(95\%\) with the same trained responses (Fig.~\ref{fig:updates}). Simulations used to set confidence thresholds at \(i=1\) reproduce the same excess at the endpoint and give no warning of the poor coverage for unrestricted motion.
	
	An error in the detector response can arise even when we know the dynamics exactly. Suppose the detector shifts the reading by \(0.25\) to the right for particles that turn at least twice. At a given interior position and time the fraction of these particles increases with \(\theta\). A calibration that averages over paths at \(\theta=1\) therefore underestimates the mean shift at \(\theta=2.7\). The fit interprets the excess of readings on the right as evidence for fewer reversals. To isolate this bias from any error in training, we use the exact responses of the two classes of paths. With their mixture fixed at \(\theta=1\), the fitted rate tends to \(2.477\) as the number of observations grows.
	
	More training data at \(\theta=1\) would determine the wrong mixture for \(\theta=2.7\) more precisely. To test our choice of state we vary the reversal rate and compare the mean error \(x-az\) at the two rates in common position bins at fixed time. We detect the shift of \(0.25\) in all 220 trials, but a shift of \(0.05\) in fewer than half (Appendix~\ref{app:tracking}). Even a precise comparison of means could miss a change in the tails.
	
	A discrepancy prompts us to examine which tracks give different readings at the same position. Here one extra bit records whether the particle turned at least twice. Averaging the two exact responses with the calculated class probabilities at each trial rate recovers \(2.700\) in the same limit.
	
	By retaining more of the simulated physics we can ask a network to learn less. Supplying \(\theta\) as an input would ask it to learn how the mixture changes with the dynamics. With the turn label it need only learn the response within each class. The experiment still measures only \(x\) at time \(a\).
	
	\subsection{Revising theoretical calculations without double counting}
	\label{sec:ring}
	
	Once the physical state determines the probabilities for the next step, the calibration need only cover the states at which we reuse it. In Fig.~\ref{fig:controlled}(b) the route with three long jumps reaches the same site \(y\) on a ring as the route without jumps. From there the probabilities of staying put and moving to either side depend only on \(y\).
	
	The parameter \(\theta\) we wish to measure controls how strongly production favours one side of the ring. A particle travels from its source \(z\) to \(y\), then makes a local move to \(v\). The detector records an angular bin \(x\) or a miss. Equation~\eqref{eq:simmarkov} gives
	\begin{equation}
		p(x\mid\theta)=\sum_{z,y,v}
		\underbrace{T(z\mid\theta)}_{\text{source}}\,
		\underbrace{M(y\mid z)}_{\text{propagation}}\,
		\underbrace{K(v\mid y)}_{\text{local move}}\,
		\underbrace{D(x\mid v)}_{\text{readout}} .
		\label{eq:ring}
	\end{equation}
	The simulation used for calibration forbids long jumps. The three-jump route therefore has zero probability, and no reweighting of the original paths can generate it. Yet every arrival site \(y\) is populated. We can fit \(K\) to simulated pairs \((y,v)\) and insert a new propagation law \(M\) that allows long jumps. The same reasoning would allow us to include a new production mechanism if it populated already calibrated states and left their subsequent evolution unchanged.
	
	For a change in propagation we could equally well learn the combined response \(D_{\rm eff}(x\mid y)\) from arrival sites and readings. A change in the detector resolution distinguishes the two choices. We broaden the readout by \(55\%\) and compare our estimates of \(\theta\) with a reference fit using the known probabilities. Retaining the old \(D_{\rm eff}\) gives a root mean square (RMS) discrepancy of \(0.60\) reference standard deviations. Combining the fitted \(K\) with the new readout reduces the discrepancy to \(0.05\) (Appendix~\ref{app:ring}). To make that update we needed the final site \(v\) during training and an independent description of the readout. Anticipating which calibration may change tells us which simulation labels to keep.
	
	A revision \emph{within} \(K\) can change what we need to learn from data. Consider a control experiment in which we prepare particles at known sites \(y\) but observe only \(x\). With the readout \(D\) known, the three moves give sufficiently different distributions of \(x\) to infer their probabilities (Appendix~\ref{app:ring}). For a move to \(v\) the odds relative to staying put are, by Eq.~\eqref{eq:stageweights},
	\[
	\frac{K(v\mid y)}{K(y\mid y)}
	=\frac{t_{\rm move}(v\mid y)}{t_{\rm move}(y\mid y)}
	\frac{c_{\rm move}(v,y)}{c_{\rm move}(y,y)}.
	\]
	The readings constrain the product, so either factor can account for a variation of the odds around the ring.
	
	\begin{figure*}[t]
		\centering
		\begin{tikzpicture}[font=\small]
			\definecolor{axisgray}{HTML}{525F63}
			\tikzset{ax/.style={color=axisgray,thin},curve/.style={line width=1.1pt,samples=91,domain=-1:1},plus/.style={curve,teal},minus/.style={curve,rust,dashed}}
			\begin{scope}[x=2.25cm,y=3.0cm]
				\node[anchor=west] at (-1.12,1.21) {\textbf{(a)} Efficiency at each angle};
				\foreach \y in {0,0.5,1}{\draw[black!14] (-1,\y)--(1,\y);\node[left] at (-1,\y) {\(\y\)};}
				\draw[ax] (-1,1)--(-1,0)--(1,0);
				\foreach \x in {-1,0,1}{\node[below] at (\x,0) {\(\x\)};}
				\draw[plus] plot (\x,{.5+.25*\x+.125*(5*\x*\x*\x-3*\x)});
				\draw[minus] plot (\x,{.5+.25*\x-.125*(5*\x*\x*\x-3*\x)});
				\node[teal] at (-.58,.72) {\(m_+\)};
				\node[rust] at (.55,.89) {\(m_-\)};
				\node at (0,-.30) {Direction \(z=\cos\varphi\)};
			\end{scope}
			\begin{scope}[shift={(5.95cm,0)},x=2.25cm,y=10cm]
				\node[anchor=west] at (-1.12,.363) {\textbf{(b)} Original pass probability};
				\foreach \y/\v in {0/.35,.15/.50,.30/.65}{\draw[black!14] (-1,\y)--(1,\y);\node[left] at (-1,\y) {\(\v\)};}
				\draw[ax] (-1,.3)--(-1,0)--(1,0);
				\foreach \x in {-1,0,1}{\node[below] at (\x,0) {\(\x\)};}
				\draw[plus,line width=2pt] plot (\x,{.15+\x/(6+2*\x*\x)});
				\draw[minus] plot (\x,{.15+\x/(6+2*\x*\x)});
				\node at (-.46,.232) {\(g=0\)};
				\node at (0,-.09) {Coefficient \(\theta\)};
			\end{scope}
			\begin{scope}[shift={(11.75cm,0)},x=2.25cm,y=.60cm]
				\node[anchor=west] at (-1.12,6.05) {\textbf{(c)} Change in percentage points};
				\foreach \y/\v in {0/-2.5,2.5/0,5/2.5}{\draw[black!14] (-1,\y)--(1,\y);\node[left] at (-1,\y) {\(\v\)};}
				\draw[ax] (-1,5)--(-1,0)--(1,0);
				\foreach \x in {-1,0,1}{\node[below] at (\x,0) {\(\x\)};}
				\draw[plus] plot (\x,{2.5+100*\x*((1/3+.04+.9/35)/(2*(1.018+\x*\x/3))-1/(6+2*\x*\x))});
				\draw[minus] plot (\x,{2.5+100*\x*((1/3+.04-.9/35)/(2*(1.018+\x*\x/3))-1/(6+2*\x*\x))});
				\node at (-.45,4.16) {\(g=0\to 0.30\)};
				\node at (0,-1.5) {Coefficient \(\theta\)};
			\end{scope}
		\end{tikzpicture}
		\caption{Interference reveals a difference between two detector responses. (a) The efficiencies are \(m_\pm(z)=[2+z\pm P_3(z)]/4\), with \(P_3(z)=(5z^3-3z)/2\). (b) Their averages agree for every \(\theta\) at \(g=0\). (c) At \(g=0.30\), interference between the \(p\)- and \(d\)-waves separates the pass rates. At \(\theta=0.6\) they differ by \(1.36\) percentage points. Pooling the settings conceals this difference.}
		\label{fig:twoeff}
	\end{figure*}
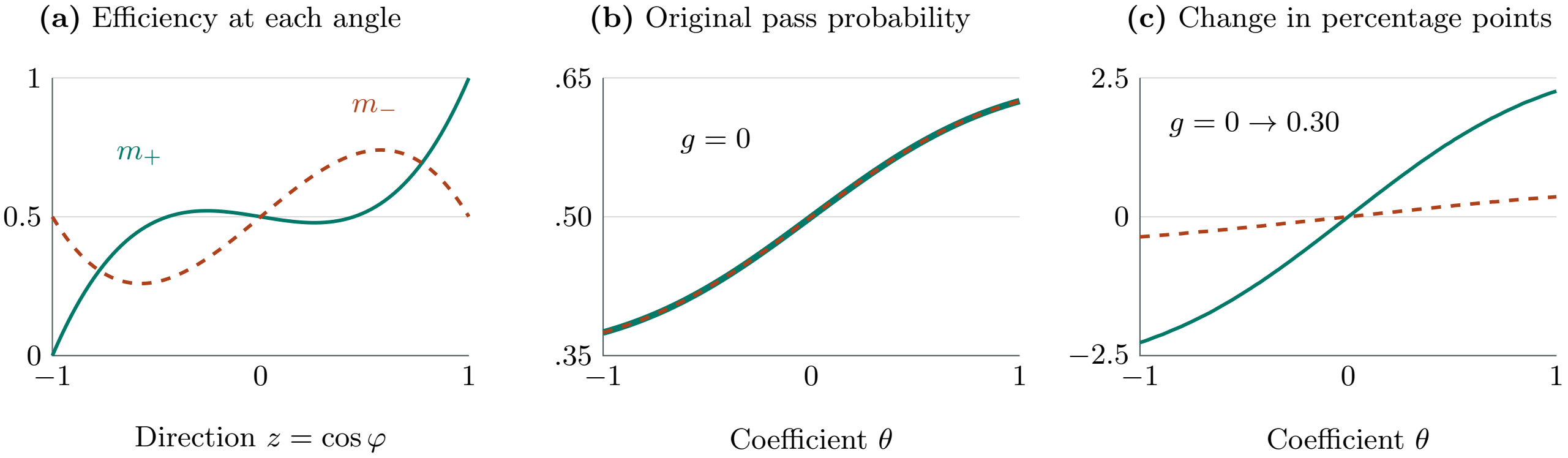
	
	\begin{table}[tbp]
		\caption{Revising the local move. The second harmonic is absent (Off) or present (On) during calibration. For the revised calculation we retain the correction (fixed) or fit it again (refit). With the harmonic present, the original fit and the refit coincide. Log loss is the decrease in log likelihood per validation reading in units of \(10^{-3}\). Both columns compare with the reference model with known probabilities. Errors are standard errors over 64 sets of controls at fixed measurement data.}
		\label{tab:correction}
		\centering
		\begin{tabular*}{\columnwidth}{@{\extracolsep{\fill}}llcc@{}}
			\toprule
			Control & Calculation & Log loss & RMS/\(\sigma_\theta\)\\
			\midrule
			Off & Original & \(11.18\pm0.09\) & \(0.569\pm0.010\)\\
			Off & Revised, fixed & \(0.086\pm0.008\) & \(0.066\pm0.006\)\\
			\midrule
			On & Original & \(0.088\pm0.009\) & \(0.081\pm0.007\)\\
			On & Revised, fixed & \(10.38\pm0.11\) & \(0.635\pm0.012\)\\
			On & Revised, refit & \(0.088\pm0.009\) & \(0.081\pm0.007\)\\
			\bottomrule
		\end{tabular*}
	\end{table}
	
	In the original calculation the logarithm of the odds completes one sinusoidal cycle around the ring. The revision adds a second harmonic, a variation that repeats twice per circuit. Since we allow both harmonics in the logarithm of \(c_{\rm move}\), the original fit can already reproduce the new contribution.
	
	Using the original calculation, we fit the correction separately to two simulated controls that differ only in the presence of the second harmonic. In its absence the correction need only account for a shift of the angular pattern and a preference for one direction. With the harmonic present the same fitting procedure absorbs it into the correction. Adding the new term to the calculation while keeping this correction fixed then counts the harmonic twice.
	
	An independent control drawn with the harmonic present, as in the measurement, lets us test the revision before refitting. In all 64 repetitions, adding the harmonic at fixed correction raises the likelihood of the validation data for the first calibration and lowers it for the second.
	
	Table~\ref{tab:correction} compares the fitted \(\theta\) with the result for known transition probabilities. We measure the RMS discrepancy in units of the statistical spread \(\sigma_\theta\) of this reference fit. With the harmonic absent during calibration, the revision removes most of the discrepancy. With it present, the same revision increases the discrepancy almost eightfold. Refitting only the correction recovers the original fitted probabilities exactly. The calculation now supplies a contribution previously inferred from data, leaving the measurement of \(\theta\) and its precision unchanged.
	
	Had we tested the revision only after refitting, the old and new descriptions would have assigned identical probabilities to every possible set of readings. Even an arbitrarily large validation sample under these conditions could not have distinguished them. Holding the correction fixed reveals that reusing it spoils the prediction. We can attribute the failure to double counting because we also have a control in which the harmonic is switched off.
	
	\subsection{Observables optimised for one coupling can miss a new amplitude}
	\label{sec:scattering}
	
	Two detector settings that are interchangeable for measuring a coupling in the original theory can respond differently to a new contribution. Predicting this difference and observing it require us to preserve different information.
	
	Consider particles scattered through an angle \(\varphi\), as in Fig.~\ref{fig:controlled}(c). The detector accepts a particle with a probability that depends on its direction \(z=\cos\varphi\). From the accepted fraction we infer the strength \(\theta\) of a \(p\)-wave, whose interference with a constant \(s\)-wave favours forward or backward scattering. A new calculation adds a \(d\)-wave of strength \(g\). Adding the amplitudes before squaring gives the angular density
	\begin{equation}
		f_{\theta,g}(z)=\frac{[1+\theta z+gP_2(z)]^2}{N_{\theta,g}},
		\label{eq:scatter}
	\end{equation}
	where \(P_2(z)=(3z^2-1)/2\) and \(N_{\theta,g}=2(1+\theta^2/3+g^2/5)\).
	
	The pass rate averages the detector efficiency over this distribution. At \(g=0\) the density is quadratic in \(z\), so by Eq.~\eqref{eq:width} even knowing the pass rate for every \(\theta\) determines only three moments of the efficiency,
	\[
	M_n^\pm=\int_{-1}^{1}z^n m_\pm(z)\,dz,\qquad n=0,1,2 .
	\]
	The two efficiencies \(D_\pm(\mathrm{pass}\mid z)=m_\pm(z)\) in Fig.~\ref{fig:twoeff}(a) agree on all three moments. They give identical pass rates despite accepting different fractions of forward particles.
	
	Interference between the \(p\)- and \(d\)-waves introduces a term proportional to \(z^3\). The two efficiencies have different third moments. Since \(m_+-m_-\) is odd, the even contribution proportional to \(g^2\) cancels in the difference of pass rates. Equation~\eqref{eq:fold} gives
	\[
	p_+-p_-=\int_{-1}^{1}(m_+-m_-)\,f_{\theta,g}\,dz
	=\frac{6\theta g}{35N_{\theta,g}} .
	\]
	The difference vanishes for every \(\theta\) at \(g=0\), providing a null test of the entire original theory. For nonzero \(\theta\) it is sensitive to the new amplitude already at first order in \(g\).
	
	The original pass rates leave this difference undetermined. We could predict it by retaining each simulated angle with the detector decision and reweighting an isotropic sample by \(2f_{\theta,g}(z)\) as in Eq.~\eqref{eq:moment}. If we anticipate a \(d\)-wave, we can exploit the fact that the squared amplitude is a polynomial of degree four. Two further moments per setting, \(M_3^\pm\) and \(M_4^\pm\), therefore suffice to predict both pass rates for arbitrary \(\theta\) and \(g\). Only the third moment enters their difference.
	
	Now suppose both efficiencies are known. For each particle the experiment chooses independently between the two settings with equal probability. The full observation \(X\) records the setting and the decision. A network trained solely to infer \(\theta\) at \(g=0\) has no incentive to retain the setting. It could reproduce every likelihood ratio in that theory using only the decision \(Y\), thereby discarding the very observable that isolates the interference.
	
	At \(\theta=0.6\) and \(g=0.30\) the pass rates differ by \(1.36\) percentage points. No value of \(\theta\) in the original theory can produce this difference. Yet a change of coupling to \(\theta_*\simeq0.682\) in the original theory reproduces the pooled rate of \(59.84\%\). For these two predictions the likelihood ratio based on \(Y\) is unity, see Eq.~\eqref{eq:compress} and Appendix~\ref{app:proof}. More data would determine the pooled rate ever more precisely without revealing that a new interaction had mimicked a change in the original coupling.
	
	We can use the angular dependence of a proposed interaction to decide which measurements to keep separate. Here the interference contributes with opposite signs in the two settings. Recording the accepted and rejected counts for each setting preserves that difference. Together with the five moments of each efficiency these counts suffice to test the extended theory without retaining individual events.
	
	In tracking we could supply the missing information by returning to the simulated trajectories. Here the detector setting must accompany the observation. Once we have pooled the counts, even a perfect calculation of the interference cannot recover the experimental test.
	
	\section{Revisiting physical measurements}
	\label{sec:applications}
	
	In associated Higgs production the event selection guides our choice of what to teach a neural network and which transitions to calibrate separately. The choice of what to preserve for a later analysis concerns both sides of the measurement. In gravitational-wave astronomy we need to retain the features of the strain that would reveal an additional harmonic (Sec.~\ref{sec:compression}). To recalculate a \(W\) spectrum we need information about individual simulated collisions (Sec.~\ref{sec:width}).
	
	\begin{figure*}[t]
		\centering
		\includegraphics[width=.99\textwidth]{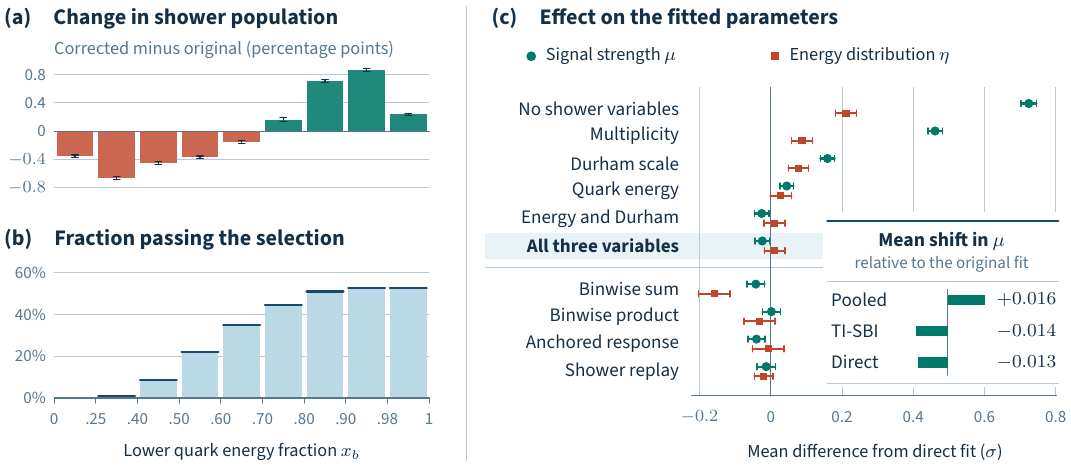}
		\caption{How the shower enters the simulated Higgs measurement. (a) Change in the fraction of showers in each bin of the lower bottom-quark energy fraction \(x_b\). (b) Acceptance with the original shower and revised fragmentation. Multiplying (a) by (b) and summing predicts the change in acceptance due to the shower correction when we retain \(x_b\) alone. Unequal bins are drawn equally wide. (c) Mean signed differences in signal strength \(\mu\) and energy ratio parameter \(\eta\) from the fit to the same observations using full simulation with both revisions, in units of its statistical spreads. Error bars give one standard error including simulation statistics. The inset shows the mean change in \(\mu\) from the \emph{original} fit. The first six rows and the TI-SBI prediction in the inset use tabulated responses. Table~\ref{tab:zhtraining} compares the three-variable table with neural estimates.}
		\label{fig:zhtransfer}
	\end{figure*}
	
	\subsection{Combining theory and calibration in Higgs measurements}
	\label{sec:zh}
	
	To infer the production rate of a Higgs boson from the number of decays we observe, we need to know what fraction of the decays we accept. In associated production,
	\begin{equation}
		e^+e^-\to ZH\to\mu^+\mu^-b\bar b\,,
		\label{eq:zhprocess}
	\end{equation}
	we identify the \(Z\) through the muon pair and the Higgs decay through the decay vertices of two bottom hadrons. Either hadron can fall below our energy threshold because its parent quark radiated too much energy or because the hadron took too little of the remaining energy in fragmentation.
	
	To revise the shower calculation we can learn a single response describing fragmentation and detection as in Eq.~\eqref{eq:fold}. To revise the detector calibration independently of fragmentation, we need to distinguish their effects on the measured events. We illustrate this further step in a reduced model using Eq.~\eqref{eq:stageweights}.
	
	\subsubsection{Learning the response to a parton shower}
	
	We would like to use a new shower calculation without repeating hadronisation and detection. An efficiency averaged over the original showers already incorporates the old radiation pattern. We must therefore decide which properties of a shower to record when we calibrate the efficiency.
	
	Since \emph{both} bottom hadrons must pass the energy cut, a shower in which either quark has radiated much of its energy is unlikely to pass. We therefore retain the energy fraction \(x_b\) of the less energetic quark. The selection also suppresses events with a well resolved third jet. To distinguish radiation patterns at similar \(x_b\) we use the resolution at which three jets merge into two \cite{DurhamJets} and the parton multiplicity. These three variables group the partonic states \(z_2\) of Fig.~\ref{fig:colliderpaths} into cells \(z\).
	
	We simulate the events with \textsc{Pythia} \cite{Pythia83} and a detector model. Hadronic \(Z\) decays measured by OPAL \cite{JadeOpalJets,OpalJetData,OpalBFrag} jointly constrain the shower coupling and fragmentation parameter \(r_b\) \cite{MonashTune}. Holding the coupling at its fitted value, we switch on the matrix-element correction to the first gluon emission \cite{NorrbinME} and independently change \(r_b\) to its fitted value (Appendix~\ref{app:pythia}).
	
	As in the tracking measurement of Sec.~\ref{sec:tracking}, we can train a neural network to predict what we observe for a given physical state. Here we give the network the shower cell \(z\) and the fragmentation parameter \(r_b\). It learns the probabilities of entering each of 18 measured bins or failing the selection. Including rejection among the outcomes \(b\) allows us to predict the accepted rate as well as the distribution of the accepted events.
	
	We train with the original shower at both values of \(r_b\). At the revised value the network supplies the response \(\widehat D_1(b\mid z)\) of Eq.~\eqref{eq:fold}. We now hold the network fixed. The corrected shower need only supply the fraction \(\widehat T_1(z)\) of events in each cell before hadronisation. Provided the calibration covers the populated cells and the response within them is unchanged, we can predict the effect of both revisions,
	\begin{equation}
		\widehat p_{11}(b)=\sum_z
		\underbrace{\widehat T_1(z)}_{\text{corrected shower}}\;
		\underbrace{\widehat D_1(b\mid z)}_{\text{fitted response}} .
		\label{eq:zhtransfer}
	\end{equation}
	To infer the signal strength \(\mu\), the production rate relative to its reference value, we insert this prediction into the count likelihood of Sec.~\ref{sec:prior}. With \(S_0\) signal events expected before selection at \(\mu=1\) and \(B_b\) background events expected in bin \(b\), the selected counts are independent Poisson variables with means
	\[
	\lambda_b(\mu)=\mu\,S_0\,\widehat p_{11}(b)+B_b .
	\]
	All comparisons use the same simulated observations. We fixed a first prediction using tabulated frequencies for \(\widehat D_1\) before generating independent samples with both revisions. We subsequently used these samples to test the neural predictions.
	
	Revised fragmentation leaves the hadrons with less energy. Averaging over the original shower therefore reduces the acceptance and increases the inferred production rate. The corrected shower makes configurations with two energetic quarks more frequent, as shown in Fig.~\ref{fig:zhtransfer}(a). Precisely these configurations have the highest acceptance in panel~(b). Their increased abundance more than compensates for the fragmentation loss, reversing the sign of the shift in \(\mu\) shown in the inset of panel~(c).
	
	For the two revisions together the frozen network predicts a mean shift of \(-0.014\) in \(\mu\), compared with \(-0.013\) from full simulation. A second network trained on the same events receives only \(r_b\) and predicts \(+0.016\). Even an exact measurement of the average acceptance for the original shower would leave the acceptance of the newly favoured configurations undetermined. More examples of the final outcomes from the original shower cannot supply this information.
	
	With the shower labels we can reweight the training events to reproduce the corrected shower frequencies and refit the second network. We then recover the shift with comparable accuracy. Learning the response at fixed \(z\) allows us to apply the new weights \emph{after} training. As the energy cut suggests, even a table indexed by \(x_b\) alone recovers the sign and most of the shift (Fig.~\ref{fig:zhtransfer}).
	
	Agreement in the total rate can conceal compensating errors. We therefore also fit the change \(\eta\) in the log ratio of signal yields in two adjacent hadron energy bins. Adding the separate changes omits the contribution in Eq.~\eqref{eq:jointchange} and shifts the two yields in opposite directions relative to the direct prediction, as shown in Fig.~\ref{fig:zhtransfer}(c). For neither fit do we resolve a gain in accuracy over multiplying relative changes bin by bin. That procedure, however, requires reconstructed events from each revision.
	
	In choosing how to learn the response we should ask how much its uncertainty contributes to the measurement. With about \(10^5\) training events per fragmentation setting, the network roughly halves the mean squared error in the conditional probabilities relative to the three-variable table on independent events from the original shower. Yet with the corrected shower the spread of each fitted parameter is essentially unchanged (Appendix~\ref{app:zhtraining}). The calibration test counts errors in each cell separately. In the measurement, errors of opposite sign can cancel in the sum in Eq.~\eqref{eq:zhtransfer}.
	
	Conversely, accurate rates can conceal a failure of the calibration in particular cells. Comparing acceptances within cells under the two shower prescriptions, we find no evidence for a difference at the fitted \(r_b\). At a second setting an exploratory comparison suggests local differences which a smaller independent sample leaves unresolved (Appendix~\ref{app:zhmeasurement}). A selection giving more weight to these cells would warrant a fresh comparison.
	
	Even perfect agreement with full simulation would leave open a bias common to both fits. In a separate study we compare the tabulated response and full simulation with the injected signal strength. Stronger radiation and a larger \(r_b\) both soften the hadron spectrum. Allowing for their correlation in the OPAL calibration and the uncertainty in vertex tagging improves interval coverage. Away from the calibration optimum we cannot establish the required accuracy at every setting (Appendix~\ref{app:zhprofile}).
	
	\subsubsection{Calibrating successive transitions}
	\label{sec:zhstages}
	
	Fewer tagged jets could indicate either a greater loss of visible energy during fragmentation or a lower tagging efficiency at a given loss. To distinguish the two we seek a measurement sensitive to energy loss before imposing the tag requirement.
	
	The hard state \(z\) specifies the production channel, collision energy and angles. The shower \(S\) has two branches, with and without radiation (\(r=1,0\)). Fragmentation \(F\) distinguishes enhanced and ordinary loss of visible energy (\(f=1,0\)). For each transition \(s\), the normalisation in Eq.~\eqref{eq:stageweights} cancels in the ratio of branch probabilities,
	\[
	\frac{K_s(1\mid u)}{K_s(0\mid u)}
	=\underbrace{\rho_s(u)}_{\text{reference odds}}\;
	\underbrace{c_s(u)}_{\text{fitted correction}} .
	\]
	The model gives the odds \(\rho_s(u)=t_s(1\mid u)/t_s(0\mid u)\). Simulated controls constrain the relative correction \(c_s(u)=c_s(1,u)/c_s(0,u)\). The input \(u\) is \(z\) for radiation and \((z,r)\) for fragmentation, so an emission can alter the subsequent loss probability.
	
	\begin{figure*}[t]
		\centering
		\includegraphics[width=.98\textwidth]{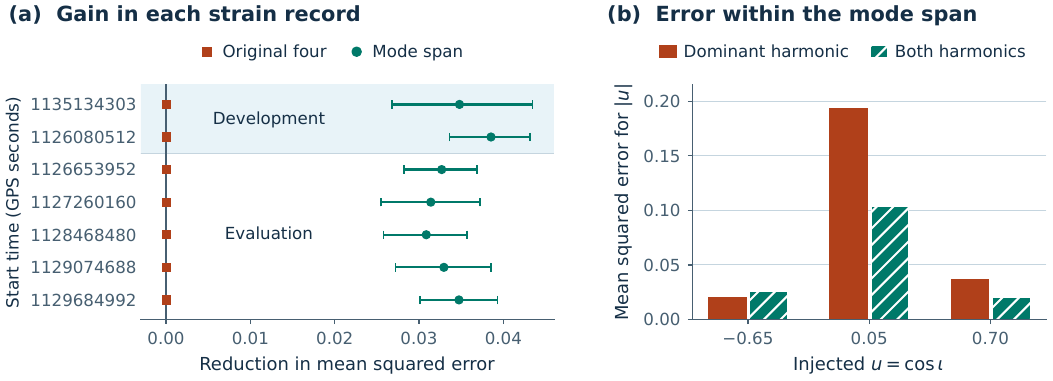}
		\caption{Effect of the higher harmonic on the inferred inclination in measured Hanford noise. (a) Reduction in mean squared error on \(|\cos\iota|\) for identical injections. Each summary uses four projections, chosen to retain the dominant harmonic (original four) or both harmonics (mode span). The two shaded records were used in development. The remaining five were analysed with the projections and noise models fixed. Simultaneous \(95\%\) intervals account for time correlations (Appendix~\ref{app:gw}). (b) Mean squared error within the mode span at each inclination, averaged equally over all seven records. An edge-on binary has \(u=0\).}
		\label{fig:waves}
	\end{figure*}
	
	Energy loss lowers the dijet mass. At fixed input, the probability of falling below a mass threshold is \(d_0\) for ordinary loss and \(d_1\) for enhanced loss. If a fraction \(p\) of events undergo enhanced loss, the expected fraction below threshold is
	\[
	f_+=(1-p)d_0+p\,d_1 .
	\]
	Labelled simulations give us \(\widehat d_0,\widehat d_1\). From the measured fraction \(\widehat f_+\) in the control sample at the original reference odds \(\rho_s^{(0)}\) we infer the mixture and hence the correction,
	\begin{equation}
		\widehat p=\frac{\widehat f_+-\widehat d_0}{\widehat d_1-\widehat d_0},
		\qquad
		\widehat c_s=\frac{\widehat p}{\rho_s^{(0)}(1-\widehat p)} .
		\label{eq:zhcontrol}
	\end{equation}
	We can thus measure the abundance of each branch without identifying it event by event. If \(d_1=d_0\), however, the control tells us nothing about \(p\). For fixed \(d_0,d_1\), an error in the measured fraction translates into an error in \(\widehat p\) larger by a factor \(1/|d_1-d_0|\). We should therefore choose a threshold that separates the branches well enough to resolve their mixture with the available data.
	
	For radiation we generate the control sample with reference odds \(1/5\) and a correction of \(7/6\), giving an emission probability of \(7/37\). A noisy radiation indicator allows us to estimate the correction. When the calculated odds change to \(1/3\), the same correction gives
	\[
	p_{\rm rad}=\frac{(1/3)(7/6)}{1+(1/3)(7/6)}=0.28
	\]
	in place of \(0.25\) from the revised calculation alone. Two further controls, with and without radiation, determine the loss probabilities. At the revised odds the fitted corrections improve the likelihood in all three independent validation samples (Appendix~\ref{app:zh}).
	
	We infer a \(CP\)-odd Higgs coupling \(k\) from events with at least one tagged jet. The muon angles retain sensitivity to its sign even when the interference cancels in the total rate. We calculate the differential cross section \(H_{k,\beta}\), including backgrounds with relative normalisation \(\beta\).
	
	In this reduced model we know the form of the detector response. Labelled simulation supplies the reconstruction and tagging efficiencies and the means and widths of the Gaussian mass distributions. We estimate the tagging efficiency for each pair \((r,f)\) and include failed reconstructions so that \(D_{\rm sel}\) integrates to the acceptance. For integrated luminosity \(\mathcal L\) we fit the event count and the distribution of readings \(x\) using the intensity
	\begin{equation}
		\begin{aligned}
			\lambda_{k,\beta}(x)
			&=\mathcal L\sum_{r,f}\int H_{k,\beta}(dz)\,S(r\mid z)\\
			&\quad{}\times F(f\mid z,r)\,D_{\rm sel}(x\mid z,r,f).
		\end{aligned}
		\label{eq:zhintensity}
	\end{equation}
	
	The original calibration overestimates the tagging efficiency for jets with enhanced loss. Revising radiation and fragmentation makes precisely these jets more frequent. As Eq.~\eqref{eq:jointchange} anticipates, the same tagging correction then has a larger effect on the selected sample. The RMS shift in the fitted coupling due to the tagging correction grows by about a third (Table~\ref{tab:zhstages}).
	
	At both benchmark values of \(k\) the joint shift is about \(0.71\,\sigma_k\) RMS, where \(\sigma_k\) is the statistical spread of the fully revised reference fit. We predict this shift with an RMS error of \(0.024\,\sigma_k\). Here the corrections remain valid by construction. Our controls distinguish the branches and allow us to fit the corrections separately. As the transport example shows, establishing that we can reuse them requires a further test of the revised prediction before refitting (Sec.~\ref{sec:ring}).
	
	\subsection{Preserving sensitivity to higher gravitational-wave harmonics}
	\label{sec:waves}
	
	In the dominant harmonic, a distant binary seen face on can resemble a closer pair of black holes seen at an angle. Distance scales all harmonics equally, whereas each has its own angular pattern. Their relative strengths can therefore reveal the inclination \(\iota\) of the orbital axis to the line of sight. To exploit an improved calculation of the waveform we must still be able to measure these relative strengths in the recorded strain.
	
	We inject simulated signals containing both harmonics into strain measured at LIGO Hanford \cite{XHM,AbbottOpenO1,GWOSCData}. We reduce each observation to four numbers. One choice retains the patterns that best reproduce the dominant harmonic over a small range of masses. The other spans both harmonics at the injected masses. For each summary we fit the same signals with the dominant harmonic alone and with both. A reflection symmetry in this single detector leaves the sign of \(u=\cos\iota\) undetermined \cite{RouletSymmetry}, so we estimate \(|u|\) by its posterior mean.
	
	For source parameters \(\vartheta\), the state distribution \(T_i\) in Eq.~\eqref{eq:fold} assigns unit probability to the calculated waveform \(z=h_i(\vartheta)\). Here \(h_0\) contains the dominant harmonic and \(h_1\) includes the weaker harmonic as well.
	
	If the noise is additive and independent of the signal, changing the waveform simply translates the distribution of readings. We can therefore calibrate the response using noise alone. We apply the same projection \(P\) to the injected strain \(X\), the waveform and independent stretches of Hanford noise. From the latter we estimate the mean and covariance of a four-dimensional Gaussian density \(g_P\), allowing for correlations between the projections. The likelihood of \(y=PX\) then follows from Eq.~\eqref{eq:fold} \cite{EmmaRNLE},
	\begin{equation}
		p_{i,P}(y\mid\vartheta)
		= D_P(y\mid h_i(\vartheta))
		= g_P\!\left(y-Ph_i(\vartheta)\right).
		\label{eq:wave}
	\end{equation}
	At fixed source parameters the original calculation generates only \(h_0\). No reweighting can turn it into a different waveform \(h_1\). Yet we can evaluate the likelihood for either waveform by translating the same calibrated noise distribution. Only \(P(h_1-h_0)\) distinguishes the two predictions after compression. If it vanishes for all source parameters, the likelihood ratio of Sec.~\ref{sec:compression} is unity for every reading, however well we know the noise.
	
	The original projections retain over \(98\%\) of the power in the dominant harmonic and less than \(0.4\%\) of the weaker one. With the dominant harmonic alone, both summaries give virtually identical mean squared errors on \(|u|\). In the five records analysed after fixing the projections and noise models, adding the higher harmonic reduces this error by less than \(0.1\%\) with the original projections and by \(39\%\) when we retain both harmonics, as shown in Fig.~\ref{fig:waves}(a).
	
	The dominant harmonic alone gives a mean estimate close to one half at all three orientations. The bias is largest for nearly edge-on binaries, where \(|u|\) is close to zero. These systems gain the most from measuring the relative strengths of the harmonics, as Fig.~\ref{fig:waves}(b) illustrates. At one inclination the increased scatter between injections outweighs the reduction in bias (Appendix~\ref{app:gw}).
	
	The original measurement gave us little guidance on which four numbers to keep. Here we knew the masses and could anticipate the extra harmonic. More generally, we can project the \emph{difference} between plausible waveforms onto each proposed set of observables and compare what survives with the measured noise before discarding the full strain.
	
	\begin{figure*}[t]
		\centering
		\begin{tikzpicture}[font=\small]
			\begin{scope}[x=.111cm,y=.138cm]
				\node[anchor=west] at (-3,15.2) {\textbf{(a)} Change at fixed \(s\) (\%)};
				\foreach \y in {-10,-5,0,5,10}{
					\draw[black!14] (0,\y)--(40,\y);
					\node[left] at (0,\y) {\(\y\)};}
				\draw[black!55] (0,11)--(0,-11)--(40,-11);
				\draw[black!50,dashed] (0,0)--(40,0);
				\foreach \v/\x in {60/0,70/10,80/20,90/30,100/40}{\node[below] at (\x,-11) {\(\v\)};}
				\draw[teal,line width=1.1pt] plot coordinates {
					(0,10.04965) (0.25,10.04804) (0.5,10.04637) (0.75,10.04464) (1,10.04284) (1.25,10.04098) (1.5,10.03904) (1.75,10.03703) (2,10.03493) (2.25,10.03276) (2.5,10.03049) (2.75,10.02814) (3,10.02568) (3.25,10.02312) (3.5,10.02045) (3.75,10.01766) (4,10.01475) (4.25,10.01171) (4.5,10.00853) (4.75,10.00520) (5,10.00171) (5.25,9.99806) (5.5,9.99422) (5.75,9.99020) (6,9.98597) (6.25,9.98153) (6.5,9.97685) (6.75,9.97192) (7,9.96672) (7.25,9.96124) (7.5,9.95544) (7.75,9.94931) (8,9.94282) (8.25,9.93594) (8.5,9.92864) (8.75,9.92088) (9,9.91263) (9.25,9.90383) (9.5,9.89445) (9.75,9.88442) (10,9.87369) (10.25,9.86219) (10.5,9.84984) (10.75,9.83656) (11,9.82224) (11.25,9.80679) (11.5,9.79007) (11.75,9.77195) (12,9.75225) (12.25,9.73080) (12.5,9.70737) (12.75,9.68172) (13,9.65356) (13.25,9.62254) (13.5,9.58828) (13.75,9.55029) (14,9.50802) (14.25,9.46081) (14.5,9.40786) (14.75,9.34821) (15,9.28068) (15.25,9.20384) (15.5,9.11593) (15.75,9.01474) (16,8.89750) (16.25,8.76071) (16.5,8.59988) (16.75,8.40922) (17,8.18114) (17.25,7.90562) (17.5,7.56928) (17.75,7.15406) (18,6.63539) (18.25,5.97973) (18.5,5.14150) (18.75,4.06000) (19,2.65898) (19.25,0.85611) (19.5,-1.39968) (19.75,-4.03235) (20,-6.67372) (20.25,-8.56701) (20.5,-8.88863) (20.75,-7.46157) (21,-4.94653) (21.25,-2.20417) (21.5,0.24211) (21.75,2.22791) (22,3.77537) (22.25,4.96548) (22.5,5.88160) (22.75,6.59230) (23,7.14966) (23.25,7.59201) (23.5,7.94731) (23.75,8.23601) (24,8.47317) (24.25,8.66996) (24.5,8.83479) (24.75,8.97405) (25,9.09264) (25.25,9.19438) (25.5,9.28224) (25.75,9.35860) (26,9.42534) (26.25,9.48399) (26.5,9.53578) (26.75,9.58173) (27,9.62266) (27.25,9.65928) (27.5,9.69215) (27.75,9.72178) (28,9.74855) (28.25,9.77284) (28.5,9.79492) (28.75,9.81505) (29,9.83347) (29.25,9.85034) (29.5,9.86584) (29.75,9.88011) (30,9.89328) (30.25,9.90545) (30.5,9.91672) (30.75,9.92718) (31,9.93690) (31.25,9.94595) (31.5,9.95439) (31.75,9.96227) (32,9.96964) (32.25,9.97654) (32.5,9.98301) (32.75,9.98909) (33,9.99480) (33.25,10.00017) (33.5,10.00524) (33.75,10.01001) (34,10.01452) (34.25,10.01879) (34.5,10.02282) (34.75,10.02664) (35,10.03026) (35.25,10.03369) (35.5,10.03695) (35.75,10.04005) (36,10.04300) (36.25,10.04580) (36.5,10.04847) (36.75,10.05102) (37,10.05344) (37.25,10.05576) (37.5,10.05797) (37.75,10.06009) (38,10.06211) (38.25,10.06405) (38.5,10.06590) (38.75,10.06767) (39,10.06937) (39.25,10.07101) (39.5,10.07257) (39.75,10.07407) (40,10.07552)
				};
				\node at (20,-16.3) {Invariant mass \(\sqrt{s}\) (GeV)};
			\end{scope}
			\begin{scope}[shift={(5.98cm,-.966cm)},x=.037cm,y=.552cm]
				\node[anchor=west] at (-9,5.55) {\textbf{(b)} Change in shape (\%)};
				\foreach \y in {0,1,2,3,4}{
					\draw[black!14] (0,\y)--(120,\y);
					\node[left] at (0,\y) {\(\y\)};}
				\draw[black!55] (0,4.5)--(0,-1)--(120,-1);
				\draw[black!50,dashed] (0,0)--(120,0);
				\foreach \v/\x in {40/0,60/20,80/40,100/60,120/80,140/100,160/120}{\node[below] at (\x,-1) {\(\v\)};}
				\foreach \x/\y/\e in {
					42.5/-0.06761/0.07505,
					47.5/-0.22966/0.08234,
					52.5/-0.22419/0.08624,
					57.5/-0.09067/0.06348,
					62.5/-0.16530/0.03730,
					67.5/-0.23055/0.04394,
					72.5/-0.17955/0.04887,
					77.5/-0.21196/0.08487,
					82.5/-0.08466/0.04341,
					87.5/-0.12196/0.05681,
					92.5/0.05206/0.04732,
					97.5/0.23379/0.07088,
					102.5/0.23979/0.08115,
					107.5/0.57912/0.15923,
					112.5/0.72162/0.12687,
					117.5/0.88012/0.16261,
					122.5/0.90103/0.25843,
					127.5/1.59971/0.19494,
					132.5/1.56944/0.22843,
					137.5/1.86403/0.26767,
					142.5/1.88111/0.64028,
					147.5/2.67846/0.83612,
					152.5/1.84832/0.72140,
					157.5/2.87694/1.30169}{
					\draw[rust,line width=.65pt] ({\x-40},{\y-\e})--({\x-40},{\y+\e});
					\fill[rust] ({\x-40},\y) circle[radius=1.6pt];}
				\node at (60,-2.33) {Transverse mass \(m_T\) (GeV)};
			\end{scope}
			\begin{scope}[shift={(12.19cm,-.6072cm)},x=.041cm,y=.00552cm]
				\node[anchor=west] at (-14,490) {\textbf{(c)} Fitted mass shift (MeV)};
				\foreach \y in {-100,0,100,200,300}{
					\draw[black!14] (0,\y)--(100,\y);
					\node[left] at (0,\y) {\(\y\)};}
				\draw[black!55] (0,385)--(0,-165)--(100,-165);
				\draw[black!50,dashed] (0,0)--(100,0);
				\node at (21,-273) {Shape};
				\node at (73,-273) {Shape and count};
				\foreach \x/\y in {5.56/-95.767,13.89/-103.831,22.23/-105.120,30.55/-107.280,7.53/-104.994,15.86/-114.625,24.18/-100.922,32.52/-125.025,9.48/-116.148,17.82/-125.288,26.14/-111.297,34.48/-123.738,11.45/-112.884,19.77/-98.312,28.11/-114.552,36.44/-122.944,13.41/-106.533,21.73/-126.663,30.06/-114.807,7.04/-109.105,15.37/-112.676,23.70/-124.909,32.02/-117.865,9.00/-101.872,17.32/-94.309,25.66/-109.029,33.98/-125.821,10.96/-101.581,19.29/-100.219,27.62/-117.498,35.95/-110.786,12.92/-114.088,21.25/-131.686,29.57/-112.329,6.54/-116.801,14.88/-113.046,23.20/-120.761,31.54/-102.350,8.51/-109.804,16.84/-106.711,25.16/-118.088,33.49/-118.996,10.46/-125.523,18.80/-116.600,27.12/-107.631,35.45/-106.026,12.43/-113.898,20.75/-119.471,29.09/-115.496,6.05/-101.522,14.38/-114.294,22.71/-119.476,31.05/-99.286,8.02/-113.682,16.34/-107.332,24.68/-114.330,33.00/-103.772,9.97/-90.374,18.30/-116.254,26.63/-101.024,34.97/-113.608,11.94/-101.156,20.27/-124.242,28.59/-102.462}{\fill[teal,opacity=.55] (\x,\y) circle[radius=1.1pt];}
				\draw[teal,line width=1.3pt] (2,-111.696)--(40,-111.696);
				\node[anchor=west,text=teal] at (42,-112) {\(-112\)};
				\foreach \x/\y in {57.56/233.673,65.89/236.186,74.22/232.578,82.56/247.273,59.52/230.342,67.86/223.026,76.19/226.892,84.52/332.214,61.48/222.001,69.81/284.499,78.14/242.192,86.47/297.209,63.45/252.041,71.78/229.779,80.11/274.056,88.44/309.998,65.41/250.201,73.73/289.978,82.06/286.182,59.03/231.154,67.36/262.274,75.69/249.625,84.03/284.982,61.00/219.292,69.33/234.274,77.66/316.915,85.98/287.126,62.95/232.979,71.28/247.770,79.61/258.293,87.94/246.727,64.92/253.742,73.25/281.228,81.58/275.322,58.55/269.141,66.88/256.211,75.20/338.399,83.53/250.426,60.51/217.950,68.83/223.309,77.17/284.117,85.50/245.806,62.47/285.569,70.80/264.962,79.12/227.469,87.45/241.660,64.42/265.836,72.75/264.985,81.08/263.664,58.05/223.140,66.39/249.737,74.72/238.225,83.05/274.788,60.02/286.208,68.34/245.242,76.67/282.441,85.00/253.873,61.98/210.904,70.31/280.859,78.64/212.279,86.97/298.643,63.94/260.469,72.27/273.325,80.59/222.254}{\fill[rust,opacity=.55] (\x,\y) circle[radius=1.1pt];}
				\draw[rust,line width=1.3pt] (54,257.717)--(92,257.717);
				\node[anchor=east,text=rust] at (52,258) {\(+258\)};
			\end{scope}
		\end{tikzpicture}
		\caption{Effect of increasing the assumed \(W\) width by \(10\%\) at fixed couplings. We show the percentage change in the normalised signal spectrum (a) at fixed invariant mass and (b) in \(5\GeV\) bins of the measured transverse mass. The vertical scales differ. Bars in (b) give one Monte Carlo standard error from eight simulation blocks. (c) Each point gives the change in the fitted mass for one of 64 experiments, with horizontal offsets for visibility. Lines show the means. Both fits use the measured shape and auxiliary constraint. The second also uses the total event count.}
		\label{fig:width}
	\end{figure*}
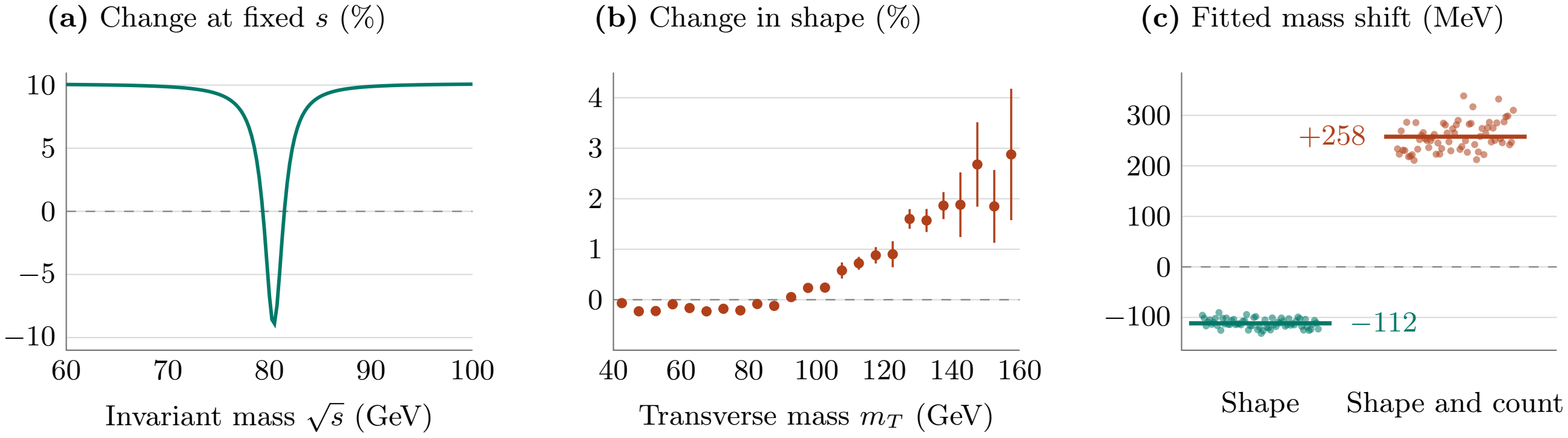
	
	\subsection{Reinterpreting a \texorpdfstring{\(W\)}{W} mass measurement with a revised width}
	\label{sec:collider}
	\label{sec:widthtest}
	
	The complementary decision concerns the information we keep from the simulation. Consider two simulated \(W\) bosons produced in the same channel and decaying to a positron and a neutrino. We infer the transverse mass \(m_T\) from the positron momentum and the transverse momentum imbalance. Since the longitudinal neutrino momentum is unknown, two events in the same \(m_T\) bin can have quite different invariant masses \(\sqrt{s}\) of the lepton pair. One may lie close to the \(W\) resonance and the other far from it. Changing the channel normalisation multiplies both weights by the same factor. A change in width affects them differently.
	
	We simulate \(pp\to W^+(\to e^+\nu)+2\) partons in selected leading-order channels. At the hard interaction in Fig.~\ref{fig:colliderpaths}, the reference weight \(t_{\rm H}\) of Eq.~\eqref{eq:stageweights} comes from the calculated partonic cross section. For \(c_{\rm H}\) we take the product of the two protons' parton distributions from the published NNPDF fit \cite{NNPDF}. Multiplying these weights gives the differential cross section \(d\sigma\), whose normalisation we retain.
	
	For a partonic state \(z\), the detector response \(D(b\mid z)\) gives the probability of passing the cuts and entering bin \(b\) of \(m_T\). For quark--antiquark and quark--gluon production, the rate form of Eq.~\eqref{eq:fold} gives the expected bin count
	\[
	\lambda_b=\mathcal L\!\int D(b\mid z)
	\big[d\sigma_{q\bar q}(z)+\beta\,d\sigma_{qg}(z)\big]+B_b ,
	\]
	where \(\mathcal L\) is the integrated luminosity and \(B_b\) the background. Since the detector model is fixed, we can evaluate the integral without fitting a response density. We simulate the momentum measurements for each event and sum the weights of those that pass the cuts in each bin.
	
	We fit the observed counts together with a simulated auxiliary measurement constraining the relative normalisation \(\beta\). As in Eq.~\eqref{eq:components}, storing the two predicted spectra separately suffices to vary \(\beta\) after binning.
	
	At fixed couplings the mass \(m\) and width \(\Gamma\) enter both channels through the pole factor
	\begin{equation}
		F_{m,\Gamma}(s)=\big[(s-m^2)^2+m^2\Gamma^2\big]^{-1}.
		\label{eq:pole}
	\end{equation}
	Increasing the width suppresses the event near the resonance more strongly. Once we have added the two event weights, their sum no longer tells us how much to suppress each contribution. Even the spectra at several trial masses in our study cannot determine the revised prediction for every response (Sec.~\ref{sec:width} and Appendix~\ref{app:widthfits}).
	
	Before combining simulated events we can check whether a revision multiplies all their weights by the same factor. If it does, the bin total suffices. Otherwise we need enough information to calculate the weighted mean of the factors in Eq.~\eqref{eq:moment}. Here \(F_{m,\Gamma'}(s)/F_{m,\Gamma}(s)\) depends only on \(s\), which the weights at the trial masses already encode. By retaining each event's weights with its measured bin we can revisit the width without repeating the detector simulation or reconstructing the longitudinal neutrino momentum in the data.
	
	Increasing the assumed width by \(10\%\) reduces the signal yield but raises the fraction at high \(m_T\), as shown in Fig.~\ref{fig:width}(a,b). To isolate the effect on the shape we condition on the observed count and fit the distribution of signal and background across the bins. In this sample increasing the trial mass also raises the fraction at high \(m_T\). The fit therefore compensates for the additional weight in the tail by lowering the mass. The mean shift is \(-112\MeV\).
	
	Including the probability of observing the total count reverses the sign in every simulated experiment, as Fig.~\ref{fig:width}(c) shows. Both a larger quark--gluon contribution and a higher mass help restore the missing yield. The count outweighs the opposing preference of the shape, and the fitted mass rises by \(258\MeV\) on average. Both signs survive changes in the fit to the simulated spectra, although the positive shift ranges from \(250\) to \(280\MeV\) (Appendix~\ref{app:widthfits}). To reproduce this inference we need the individual weights to recalculate the bin contents and their absolute normalisation to predict the total count.
	
	\section{Conclusions}
	\label{sec:conclusions}
	
	In this paper we have developed theory-improved simulation-based inference as a framework for combining theoretical calculations and experimental knowledge in a single likelihood. Our starting point was that the physics we wish to investigate should guide what we ask a machine to learn. By retaining the physical quantities that connect successive stages of a simulation, we have shown how to develop and test individual contributions at several stages and follow their combined influence on a measurement.
	
	One lesson we draw from this construction is that retaining more of the simulated physics can simplify the learning problem. In tracking, we trained a neural network to describe how a detector responds to a particle at a given position and time. Provided the response there was independent of how the particle arrived, we could improve our calculation of its motion through successive approximations without retraining the network. By varying the mixture of paths leading to the same position we could also test that assumption.
	
	In simulated Higgs production, requiring both bottom hadrons to pass an energy threshold suggested that we should retain the energy of the less energetic quark. Averaging over the original shower gave the wrong sign for the shift in the inferred production rate. By learning the response at fixed shower properties we could incorporate an improved radiation calculation without retraining. Both a neural network and a simple table recovered the shift. The network could estimate the response within shower cells more accurately, yet the precision of the measurement barely changed. We should therefore judge a calibration by the uncertainty it induces in the physical parameter as well as by its accuracy on individual events.
	
	We have also shown why contributions that we can determine separately must be propagated together. In a reduced Higgs model we used simulated controls to infer the probabilities of radiation and subsequent energy loss without having to reconstruct the history of each event. Revising both processes made jets with a large tagging correction more common. As a result, the RMS shift in the fitted coupling due to the same tagging correction grew by about a third.
	
	A calibration can itself contain a contribution that we subsequently learn to calculate. In our transport study we showed how retaining the original calibration could then count the contribution twice, whilst refitting it immediately would conceal the problem. We therefore advocate testing the revised prediction against independent controls before deciding which parts of the calibration to retain.
	
	Predicting a change and observing it impose different requirements. In a simulated \(W\) mass measurement we could use individual event weights to recalculate the spectrum for a different width. No refinement of a calculation, however, can restore a feature discarded from the observations. For gravitational waves injected into measured noise, two sets of four observables served the original analysis equally well. In the five records reserved for evaluation, adding a higher harmonic reduced the mean squared error on \(|\cos\iota|\) by \(39\%\) when we retained both harmonics and by less than \(0.1\%\) when we optimised the observables for the dominant harmonic alone.
	
	We see an opportunity here to use prospective advances in theory to guide the design of measurements. By considering plausible extensions of a theory while the full observations are available, we can identify which features of the data we ought to preserve. Experiments could publish the corresponding observables alongside their calibrated responses, uncertainties, correlations and range of validity. Theoretical calculations and experimental calibrations often draw on different expertise and develop on quite different timescales. Making their respective contributions to the likelihood explicit would allow theorists, experimentalists and machine learning researchers to continue improving a measurement long after data taking has ended.
	
	\section*{Data and code availability}
	The Gravitational Wave Open Science Center provides the Hanford strain records \cite{GWOSCData,AbbottOpenO1}. The full event samples, training records, individual injections, and analysis codes are held by the authors and are currently unpublished.
	
	\begin{acknowledgments}
		This research used the data and services of the Gravitational Wave Open Science Center, supported by the LIGO Laboratory, the LIGO Scientific Collaboration, and the Virgo and KAGRA collaborations.
		The authors gratefully acknowledge the computing time made available to them on the high-performance computer HoreKa 2 at the National High-Performance Computing Center NHR@KIT. This centre is jointly supported by the Federal Ministry of Research, Technology and Space and the state governments participating in the National High-Performance Computing (NHR) joint funding program (\url{https://go-nhr.de/our-partners}).
		
	\end{acknowledgments}
	
	\section*{Use of artificial intelligence}
	OpenAI Codex assisted with numerical calculations, drafting and editing this manuscript. 
	\appendix
	
	\section{Compression and the scattering example}
	\label{app:proof}
	
	\paragraph{Recovering an efficiency.}
	A single revised pass rate can be determined by Eq.~\eqref{eq:width} even when the efficiency itself is unknown. To recover every bounded efficiency we need bounded completeness \cite{NeweyPowellIdentification,HallinCompleteness}. The only bounded function with zero average under every original density must vanish almost everywhere on the covered states.
	
	\paragraph{Compressing the observation.}
	Conditioning the weight \(q(Z)/h(Z)\) on \(X\) gives Eq.~\eqref{eq:moment}. Conditioning \(R_q^X(X)\) on \(Y=C(X)\) gives \(R_q^Y(Y)\) whenever \(p_q^X\ll p_h^X\), even for mutually singular state laws. The two \(\chi^2\) divergences are the variances of the corresponding ratios under the reference law, so Eq.~\eqref{eq:compress} follows from the law of total variance.
	
	Equation~\eqref{eq:posterior} preserves the conditional mean of every integrable weight. Conversely, if every covered revision with square-integrable ratio is preserved, choose the reference state law conditioned on any set \(B\) of positive probability. Its weight is \(\mathbf 1_B(Z)/\Pr_h(Z\in B)\). Equality of the ratios then gives equal conditional probabilities of \(B\) given \(X\) or \(Y\). Null sets have conditional probability zero almost surely. On a standard Borel state space a countable determining class gives simultaneous equality of the conditional laws.
	Since \(Y=C(X)\), Eq.~\eqref{eq:posterior} is equivalent to the conditional independence of \(Z\) and \(X\) given \(Y\) under the reference law \cite[Theorem~8.9]{Kallenberg2021}.
	
	\paragraph{Scattering example.}
	At \(g=0\) the densities in Eq.~\eqref{eq:scatter} span the quadratics. The efficiency difference \(P_3/2\) in Fig.~\ref{fig:twoeff} is orthogonal to this space. Only the interference term in \(zP_2\) contributes to the difference of pass rates, with \(\int_{-1}^1 P_3zP_2\,dz=6/35\). At \((\theta,g)=(0.6,0.30)\) the two rates are \(60.52\%\) and \(59.16\%\). Compared with \((\theta_*,0)\) at the same pooled rate, a pass has likelihood ratio \(1.0113\) or \(0.9887\) according to the setting. Omitting the setting gives unit ratio for either decision.
	
	\section{Controlled tests of the calibration}
	\label{app:toy_experiments}
	
	\subsection{Tracking}
	\label{app:tracking}
	
	For exactly \(r\) turns the endpoint has distribution \(F_r\), with \(F_0\) a point mass at \(z=1\). Retaining at most \(i\) turns and renormalising the Poisson probabilities gives
	\[
	T_i(dz\mid\theta,a)=
	\frac{\sum_{r=0}^{i}(\theta a)^r F_r(dz)/r!}{\sum_{r=0}^{i}(\theta a)^r/r!}.
	\]
	For \(r>0\) the turn times are ordered uniform draws. The intervening times, divided by \(a\), are uniform on the simplex. Summing alternate intervals gives the fraction of time travelling to the right,
	\[
	(1+z)/2\mid r\ \sim\
	{\rm Beta}\big(\lceil(r+1)/2\rceil,\lfloor(r+1)/2\rfloor\big).
	\]
	
	We sample \(a=0.5,1,2\) with equal probabilities. The error \(x-az\) is Gaussian with mean zero and width \(0.08\) for \(90\%\) of readings and mean \(0.16\) and width \(0.26\) otherwise. For each network we use 200,000 training pairs and 4,000 more for early stopping, placing \(10\%\) at \(z=1\) and sampling the rest uniformly. Test trajectories follow the full dynamics.
	
	Figure~\ref{fig:updates} uses \(i=1,2,4,30\), with the two intermediate cutoffs added after the initial comparison. We calibrate the likelihood-ratio threshold separately for each model and rate on 2,000 independent experiments. The paired bootstrap resamples fits and common blocks of readings or experiments at fixed thresholds.
	
	For the path-dependent response we integrate the expected score over readings and times, retaining the point mass at \(z=1\). To test for a change in response we compare mean residuals at rates \(1\) and \(2.7\) within 12 interior position bins at \(a=2\). With 2,000 tracks per rate the test rejects a common response in 12, 87 and 220 of 220 trials for shifts of \(0\), \(0.05\) and \(0.25\), respectively.
	
	\subsection{Transport and local calibration}
	\label{app:ring}
	
	On the 72-site ring we fit the strength of the source modulation and a second parameter mixing sine and cosine components. Propagation includes jumps of nine sites. The local move is by zero or six sites in either direction. The readout combines Gaussian smearing with inefficiency and counts all misses as one outcome.
	
	In the resolution test of Sec.~\ref{sec:ring} we fit \(K(v\mid y)\) by multinomial logistic regression on 60,000 simulated trajectories and apply the known readout \(D\). Alternatively, we smooth the frequencies of \(x\) at neighbouring sites \(y\) to estimate \(D_{\rm eff}(x\mid y)=\sum_v D(x\mid v)K(v\mid y)\). With the broader readout, the RMS discrepancies are \(0.051\pm0.010\) for the updated readout following \(K\) and \(0.602\pm0.023\) for the frozen \(D_{\rm eff}\), in units of the reference spread. Errors describe the variation of the mean over 16 calibration samples at fixed test data. The first fit has access to \(v\) and a model containing the true transition law.
	
	For the double counting test the final site \(v\) is hidden even during calibration. For \(n_{yx}\) readings of \(x\) at prepared site \(y\), the control log likelihood is
	\[
	\ell_{\rm ctrl}=\sum_{y,x}n_{yx}\log\!\left[
	\sum_v D(x\mid v)\frac{t_{\rm move}(v\mid y)c_{\rm move}(v,y)}{N_{\rm move}(y)}
	\right].
	\]
	For Table~\ref{tab:correction} we fix \(c_{\rm move}(y,y)=1\) and fit a constant and two sine and cosine harmonics in the log correction for each direction. The two differences between the readout distributions for moving and staying put are linearly independent at each site, so the controls can resolve both move probabilities.
	
	Each repetition uses two calibration samples and one independent validation sample, each with 800 trials per site. For the refit we reuse the calibration counts with the second harmonic present. Its contribution to the calculated log odds can be cancelled exactly by shifting the fitted coefficients.
	
	\section{Revisions in simulated Higgs production}
	\label{app:radiation}
	
	\subsection{Joint calibration to hadronic \texorpdfstring{\(Z\)}{Z} decays}
	\label{app:pythia}
	
	\begin{figure*}[t]
		\centering
		\includegraphics[width=.94\textwidth]{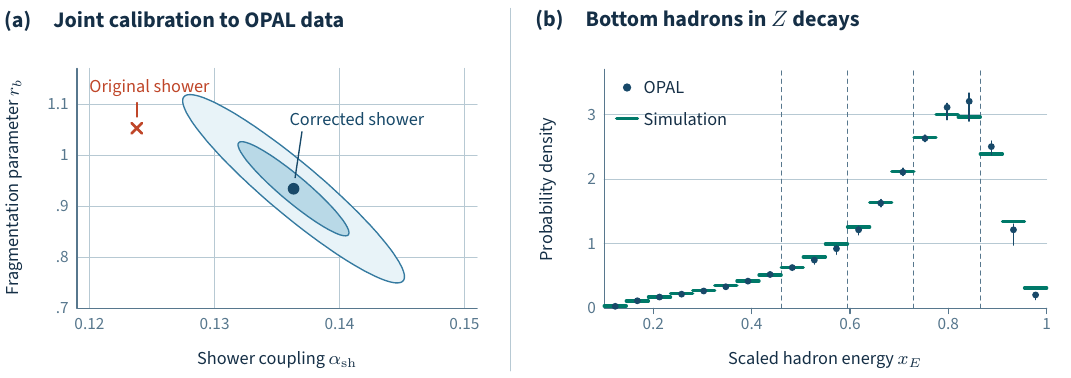}
		\caption{Calibrating two stages with the same data. (a) Fits to the OPAL three-jet fraction and bottom-hadron spectrum with and without the shower correction. The ellipses show distances of one and two in the local covariance metric of the corrected fit. (b) OPAL measures \(x_E=E_B/E_{\rm beam}\) for each weakly decaying bottom hadron in the collision frame \cite{OpalBFrag}. We compare the unfolded spectrum with independent simulation at the corrected optimum, combining statistical and directional systematic errors in quadrature. The dashed lines delimit the five groups used in the fit. Grouping conceals differences near the peak and at the upper end of the spectrum.}
		\label{fig:zhtune}
	\end{figure*}
	
	We fit the effective shower coupling \(\alpha_{\rm sh}\) and the fragmentation parameter \(r_b\) to the OPAL three-jet fraction at Durham resolution \(0.0178\) and the unfolded bottom-hadron energy spectrum \cite{JadeOpalJets,OpalJetData,OpalBFrag}. We cluster simulated events with \textsc{FastJet} \cite{FastJetManual}. Four linearly independent contrasts of the five normalised energy bins and the jet fraction enter a single quadratic fit. We include simulation uncertainty and the published spectral correlations. Since the correlations with the jet fraction are unknown, we use twice the block diagonal experimental covariance, which bounds the variance of every linear combination from above.
	
	With the first-emission correction enabled we obtain \(\alpha_{\rm sh}=0.1363\pm0.0044\) and \(r_b=0.934\pm0.092\), with correlation \(-0.93\). Increasing either parameter softens the hadron spectrum. Grouping the data conceals differences near the peak and upper end of the spectrum, as shown in Fig.~\ref{fig:zhtune}(b).
	
	\subsection{Predicting the measured events}
	\label{app:zhmeasurement}
	
	We generate \(ZH\) and \(ZZ\) events at \(250\GeV\) with \textsc{Pythia}~8.303, omitting initial-state radiation and secondary bottom pairs. At \(\alpha_{\rm sh}=0.1363\) we switch on the first-emission correction (\(i=1\)) and independently change the Lund--Bowler parameter \(r_b\) from \(0.67\) to \(0.934\) (\(j=1\)). We simulate decay lengths, vertex acceptance and tagging for the two bottom hadrons. The recoil mass \(M\) has resolution \(8\GeV\). We smear the jet resolution and use a two-Gaussian energy response motivated by Ref.~\cite{SLDBFrag}.
	
	We require two reconstructed vertices, \(y_{23}^{\rm rec}<0.02\) and \(x_B^{\rm rec}>0.50\), where \(x_B^{\rm rec}\) is twice the smaller measured hadron energy divided by \(M\). Two mass intervals, three resolution intervals and three energy intervals give the 18 selected bins. In Sec.~\ref{sec:zh} we take \(S_0=2000\) and \(B_b=1000\,p_{ZZ}(b)\). For both signal and background, independent samples supply the full simulation templates and the means for 4,000 Poisson experiments at \(\mu=1\).
	
	For \(M>108\GeV\) and \(y_{23}^{\rm rec}<0.003\) we divide \(x_B^{\rm rec}>0.65\) at \(0.78\). The shape parameter \(\eta\) multiplies the upper-to-lower signal ratio by \(e^\eta\) at fixed signal sum. After adding the backgrounds we fit the upper count conditional on the two-bin total with a binomial likelihood. The injected value is \(\eta=0\).
	
	We bin the partonic Durham resolution, the smaller quark energy fraction \(x_b=2\min(E_b,E_{\bar b})/Q\) and the parton multiplicity into \(9\times9\times3\) cells in the partonic rest frame of mass \(Q\). Each main signal template uses 24 blocks of 200,000 attempts. We count shower states before hadronisation. For the table we estimate the response from valid events at each state, including rejections, adding two effective events per cell distributed according to the pooled outcome frequencies. We merge counts before smoothing when retaining fewer shower variables.
	
	\paragraph{Comparisons in Fig.~\ref{fig:zhtransfer}.}
	The binwise sum and product use \(\widehat p_{10}+\widehat p_{01}-\widehat p_{00}\) and \(\widehat p_{10}\widehat p_{01}/\widehat p_{00}\). The anchored estimate adds \(\sum_z\widehat T_1(z)[\widehat D_1(b\mid z)-\widehat D_0(b\mid z)]\) to \(\widehat p_{10}(b)\). We clip negative entries to zero and normalise over all outcomes. For shower replay we repeat hadronisation and detection using the stored partons and colour connections.
	
	Figure~\ref{fig:zhtransfer}(c) shows mean signed differences from full simulation. We combine the sampling error in quadrature with a paired jackknife over 24 simulation blocks. In units of the reference spread \(\sigma_\mu=0.0401\), the RMS difference falls from \(0.725\) for pooled showers to \(0.045\) for \(x_b\) alone and \(0.024\pm0.020\) for all three variables. The binwise product gives \(0.002\). For \(\eta\) the sum, product and three-variable table give \(0.159\), \(0.032\) and \(0.011\) in units of \(\sigma_\eta=0.1134\). The paired \(95\%\) interval for the improvement over addition is \([0.005,0.291]\) in these units. Neither fit resolves an improvement over the product or the anchored estimate.
	
	\paragraph{Dependence on the shower within a cell.}
	We compare acceptance between shower prescriptions by summing Pearson statistics over cells and sampling at fixed margins. At the fitted \(r_b\) we find no evidence of a change. With a separate calibration at \(r_b=0.855\) the templates suggest a discrepancy that persists in the pooled data but is unresolved in the smaller independent sample alone. These exploratory tests have no adjustment for multiple comparisons.
	
	\subsection{Training a response for a revised shower}
	\label{app:zhtraining}
	
	\begin{table*}[t]
		\caption{Calibration sample size and the Higgs measurement. \(N\) is the sample size per fragmentation setting and \(K\) the number of disjoint training samples. The last row uses all valid events from \(4.8\) million attempts per setting. The first two groups give RMS differences from full simulation in units of \(\sigma_\mu\) and \(\sigma_\eta\) (Appendix~\ref{app:zhmeasurement}). We compare the frozen conditional network (Cond.), the 243-cell table, the frozen marginal network (Marg.) and its reweighted refit. The last two columns test the response probabilities on independent events with the original shower and revised fragmentation.}
		\label{tab:zhtraining}
		\centering
		\begin{tabular*}{\textwidth}{@{\extracolsep{\fill}}rrrrrrrrrrrr@{}}
			\toprule
			& & \multicolumn{4}{c}{Signal strength \(\mu\)} & \multicolumn{4}{c}{Energy ratio \(\eta\)} & \multicolumn{2}{c}{Response (\(10^{-3}\))}\\
			\cmidrule(lr){3-6}\cmidrule(lr){7-10}\cmidrule(l){11-12}
			\(N\) & \(K\) & Cond. & Table & Marg. & Refit & Cond. & Table & Marg. & Refit & Cond. & Table\\
			\midrule
			\(1\,000\)     &144 &0.955&0.937&1.356&0.946&1.436&1.434&1.419&1.472&24.954&27.358\\
			\(3\,000\)     &144 &0.565&0.573&0.983&0.572&0.708&0.720&0.751&0.717&10.686&12.500\\
			\(10\,000\)    &144 &0.365&0.369&0.850&0.365&0.454&0.457&0.502&0.459&3.564&4.660\\
			\(30\,000\)    &144 &0.184&0.184&0.770&0.183&0.291&0.289&0.355&0.290&1.140&1.785\\
			\(99\,990\)    &48  &0.102&0.103&0.736&0.103&0.146&0.145&0.258&0.145&0.294&0.612\\
			\(199\,990\)   &24  &0.063&0.065&0.728&0.064&0.104&0.103&0.237&0.103&0.137&0.320\\
			\(599\,970\)   &8   &0.041&0.042&0.726&0.042&0.078&0.080&0.227&0.080&---&---\\
			\(1\,599\,920\)&3   &0.024&0.025&0.725&0.025&0.027&0.032&0.214&0.032&---&---\\
			Full &1 &0.025&0.024&0.725&0.024&0.015&0.011&0.211&0.011&---&---\\
			\bottomrule
		\end{tabular*}
	\end{table*}
	
	Both networks train on the same events at the two values of \(r_b\) with the original shower. The conditional network receives the three cell indices and \(r_b\), the marginal network only \(r_b\). They use two hidden layers of 32 and 16 units per layer, respectively, with hyperbolic tangent activations and 19 softmax outputs. We minimise the summed cross entropy plus half the squared parameter norm by L-BFGS for up to 800 and 320 iterations, respectively.
	
	The table, conditional network and refit use the same \(4.8\) million corrected showers. For the refit we weight each event by the ratio of corrected to training frequencies in its cell at fixed \(r_b\). Empty cells receive the pooled outcome distribution. At the revised \(r_b\) these cells carry \(2.1\%\) of the corrected weight on average for \(N=1\,000\) and none for the full sample.
	
	For Table~\ref{tab:zhtraining} we draw nested samples without replacement from 24 blocks. We average squared differences over the same 4,000 experiments, \(K\) calibrations and, for neural fits, two initialisations. Omitting each block in turn from training, the corrected shower and all fit templates at fixed observations and initialisations gives full-sample jackknife errors of \(0.027\) and \(0.024\) on the conditional network's two RMS discrepancies. Doubling the iteration limits changes either discrepancy by less than \(0.007\) at every size.
	
	For samples drawn within a single block we can test the response in each cell on the other 23 blocks. If \(m\geq2\) validation events give frequencies \(q_b\), we estimate the excess Brier score by
	\[
	\sum_b [\widehat D_1(b\mid z)-q_b]^2
	-\frac{1-\sum_b q_b^2}{m-1}.
	\]
	The second term subtracts the sampling variance of the frequencies. We average over cells in proportion to \(m\). At \(N=99\,990\) the network reduces this error by \(52\%\) relative to the table. The reduction falls to \(34\%\) with twice as many iterations.
	
	At this size the spreads of the fitted \(\mu\) and \(\eta\) over calibrations and experiments are \(0.0402\) and \(0.1145\) for either method. In 12,000 paired resamples of the training blocks at fixed observations and evaluation templates the \(95\%\) intervals for the relative changes in spread are within \(\pm0.05\%\) for both parameters. We find no evidence that the network requires fewer calibration events for these measurements.
	
	\subsection{Uncertainty in the Higgs calibration}
	\label{app:zhprofile}
	
	We compare the tabulated response with full simulation at the OPAL optimum and one standard deviation in either direction along each covariance eigenvector. The two displacements and a third nuisance parameter for the vertex efficiency \(0.80\pm0.005\) have independent Gaussian auxiliary measurements. We approximate the log signal probabilities locally by linear functions of the displacements. Both signal and background scale as the square of the vertex efficiency. The OPAL data and simulation templates stay fixed.
	At the optimum, profiling the three nuisances instead of fixing them to their fluctuating auxiliary readings raises coverage of nominal \(95\%\) intervals for \(\mu\) from \(91.2\%\) to \(95.1\%\) in 4,000 experiments. Each displaced point uses 2,000 experiments. Before validation we required the absolute mean bias plus \(2.069\) times its combined simulation and sampling error to lie below \(0.20\) reference standard deviations. Along the direction of larger variance the tabulated prediction misses this criterion at both points and full simulation at one. Yet the paired RMS discrepancy stays below \(0.061\) throughout. Agreement between fits alone cannot establish their absolute accuracy.
	
	\subsection{Separate controls for successive transitions}
	\label{app:zh}
	
	In Sec.~\ref{sec:zhstages} the dimensionless coupling \(k\) adds the term \(-k\det[J,L,q,p_Z]/m_Z^2\) to the signal amplitude \(-J\cdot L\), up to a common factor. The four rows are the electron and muon currents, the incoming four-momentum and the outgoing \(Z\) momentum. The interference changes sign with \(k\) and cancels in the total rate for the symmetric selection. The muon angular distribution retains sensitivity to the sign \cite{HagiwaraZH}.
	
	\begin{table}[!tbp]
		\caption{Changes in the fitted Higgs coupling relative to the original model, except in the last row, which isolates the tag correction after revising radiation and energy loss. For each revision we give the RMS shift with known probabilities and the RMS error in that shift using fitted inputs. We subtract the signed shifts for the same observations before taking the RMS. Units are the statistical standard deviation \(\sigma_k\) of the fully revised reference fit. Each point uses 600 simulated experiments and eight calibrations.}
		\label{tab:zhstages}
		\centering
		\begin{tabular*}{\columnwidth}{@{\extracolsep{\fill}}lrrrr@{}}
			\toprule
			&\multicolumn{2}{c}{\(k=-0.35\)}&\multicolumn{2}{c}{\(k=+0.38\)}\\
			\cmidrule(lr){2-3}\cmidrule(lr){4-5}
			Revision & Shift & Error & Shift & Error\\
			\midrule
			Radiation & 0.254 & 0.011 & 0.256 & 0.011\\
			Energy loss & 0.186 & 0.005 & 0.190 & 0.005\\
			Tag calibration & 0.191 & 0.019 & 0.190 & 0.019\\
			Radiation and loss & 0.454 & 0.014 & 0.459 & 0.014\\
			All three & 0.710 & 0.024 & 0.715 & 0.024\\
			Tag after both & 0.256 & 0.024 & 0.256 & 0.023\\
			\bottomrule
		\end{tabular*}
	\end{table}
	
	The successive states in Fig.~\ref{fig:colliderpaths} are \(z_1=z\), \(z_2=(z,r)\) and \(z_3=(z,r,f)\). Five channels, two energies, the two binary labels and two charge assignments give 80 discrete histories. At \(200\,\mathrm{fb}^{-1}\) we fit the count, three angles, recoil and dijet masses, tag multiplicity and a radiation flag. A Gaussian measurement of width \(0.08\) constrains the background scale \(\beta\).
	
	Each of eight detector calibrations uses 120,000 labelled collisions and the generating functional form. We revise only the signal at \(250\GeV\), keeping the \(238\GeV\) component and backgrounds fixed. The reference odds for enhanced energy loss rise from \(1/5\) to \(1/4\) without radiation and to \(3/8\) with radiation. With the original corrections the respective probabilities rise from \(0.184\) to \(0.22\) and from \(0.186\) to \(0.30\). Each control in Eq.~\eqref{eq:zhcontrol} uses 40,000 trials before selection, with a radiation flag or a dijet mass below \(110\GeV\) at known radiation state. Independent samples of the same size test the corrections at the revised odds. For radiating events the RMS error in the fraction below threshold falls from \(1.66\) to \(0.46\) percentage points.
	
	The reference tagging probability per jet is \(0.78(1-0.055r-0.11f)\). The original calibration uses the \(f=0\) probability for both loss classes. None of the three controls uses tag counts. Only the fully revised model generates the observations in Table~\ref{tab:zhstages}. We estimate \(\sigma_k\) from 1,800 reference fits per point.
	
	\section{Gravitational-wave injections}
	\label{app:gw}
	
	We inject IMRPhenomXHM waveforms generated with LALSuite for non-spinning black holes of \(48\) and \(12\) solar masses at fixed sky position and arrival time. We use 3,256 eight-second windows from the first Hanford observing run. Within each usable window we take \(u=\cos\iota=-0.65,0.05,0.70\) in turn, drawing phase and polarisation uniformly. We set the distance so that at \(u=0.4\), zero phase and antenna factors \((0.8,0.6)\) the whitened signal including both mode pairs has norm 24. Individual norms differ.
	
	We whiten the strain and waveforms with an independent noise spectrum. The four rows of \(P\) are the leading singular vectors for the \((2,\pm2)\) modes at three nearby mass scales or an orthonormal basis for the \((2,\pm2)\) and \((3,\pm3)\) modes at the injected masses. The former retain \(98.41\)--\(99.38\%\) and \(0.342\)--\(0.366\%\) of the respective mode powers. We fit the Gaussian noise model on 429 calibration windows and select covariance shrinkage on 444 others. Reweighting samples of source parameters requires coverage of the revised posterior \cite{PayneHigher}. Evaluating Eq.~\eqref{eq:compress} for the full strain would require its likelihood ratio.
	
	We integrate over distance, orbital phase and polarisation with uniform priors on \(u\in[-0.99,0.99]\), phase and polarisation and a log-uniform distance prior from 50 to 3,000 Mpc. In a separate quadrature check on 64 windows, refinement moved one loud event's estimate by \(0.040\) posterior standard deviations, exceeding our \(0.02\) tolerance. We draw no conclusion about population coverage.
	
	We fixed the projections and noise fits after studying two records. The remaining five contain 2,525 windows. We weight inclinations equally within windows, windows equally within records and records equally. The reduction in mean squared error for the mode span is \(39\%\) on the five subsequent records and \(40\%\) on all seven. At \(u=-0.65\) the bias decreases but the spread increases enough to raise the error. The intervals in Fig.~\ref{fig:waves}(a) use 10,000 paired resamples of \(64\) s blocks with a Bonferroni adjustment for seven records and three contrasts.
	
	\section{Reinterpreting the simulated \texorpdfstring{\(W\)}{W} mass measurement}
	\label{app:collider}
	
	\subsection{Event selection and likelihood}
	\label{sec:oneevent}
	
	At \(14\) TeV we evaluate selected tree amplitudes with MadGraph5\_aMC@NLO \cite{MadGraph} and leading-order NNPDF3.1 parton distributions \cite{NNPDF}. We omit four-quark and gluon--gluon initiated contributions and include a neutral-current background with a lost lepton. Both partons satisfy \(30<p_T/\mathrm{GeV}<500\), \(|\eta|<4.5\) and \(\Delta R>0.4\).
	
	We smear the positron momentum and both components of the transverse momentum imbalance with a fixed detector model. We require \(p_{T,e},p_T^{\rm miss}>25\GeV\) and \(40<m_T/\mathrm{GeV}<160\), where \(m_T^2=2p_{T,e}p_T^{\rm miss}(1-\cos\Delta\phi)\) and \(\Delta\phi\) is the azimuthal separation.
	
	For the 24 bin counts and an independent Gaussian measurement \(\beta_{\rm obs}\) the extended log likelihood of Sec.~\ref{sec:prior} is, up to a constant,
	\begin{equation}
		\ell_{\rm ext} = \sum_b (n_b\log\lambda_b-\lambda_b)
		-\frac{(\beta_{\rm obs}-\beta)^2}{2(0.05)^2}.
		\label{eq:extended}
	\end{equation}
	At fixed total count we replace the Poisson terms by \(\sum_b n_b\log(\lambda_b/\sum_{b'}\lambda_{b'})\), retaining the auxiliary constraint. The omitted factor is the Poisson probability of the total count with mean \(\sum_b\lambda_b\).
	
	\subsection{Recovering the invariant mass}
	\label{app:widthfits}
	
	At the nominal mass \(m_{\rm ref}=80.419\GeV\) we change the width from \(\Gamma=2.0476\GeV\) to \(1.1\Gamma\). The pole factors in Eq.~\eqref{eq:pole} for the nine trial masses \(m_k\) have poles only at \(s=m_k^2\pm i m_k\Gamma\). The revised width \(\Gamma'=1.1\Gamma\) at \(m_{\rm ref}\) introduces different poles. Equality on an open interval would imply equality of the rational functions. Hence no linear combination of these nine factors can reproduce the revision.
	
	We can nevertheless recover \(s\) from the weights of each simulated event. We add the two channel weights at mass \(m_k\) and divide by the sum over all nine masses to obtain the fraction \(\pi_k\). At fixed couplings the mass-independent numerator and common sampling density cancel in the fractions, giving
	\begin{equation}
		\frac{1}{\pi_k}=\kappa\big[(s-m_k^2)^2+m_k^2\Gamma^2\big].
		\label{eq:recover}
	\end{equation}
	Here \(\kappa\) is common to the nine masses for this event. The coefficients of \(m_k^4\) and \(m_k^2\) are \(\kappa\) and \(\kappa(\Gamma^2-2s)\), respectively. Their ratio determines \(s\). In practice the leading coefficient suffices to obtain the factor that multiplies each channel weight before binning,
	\begin{equation}
		\frac{F_{m_k,\Gamma'}(s)}{F_{m_k,\Gamma}(s)}
		=\left[1+\kappa\pi_k m_k^2(\Gamma'^2-\Gamma^2)\right]^{-1}.
	\end{equation}
	The weighted average of this factor over accepted signal events in bin \(b\) gives the revised to original count ratio. Dividing by the corresponding ratio for all accepted events gives the shape ratio in Eq.~\eqref{eq:moment}.
	
	\paragraph{Numerical precision.}
	The eight signal blocks in Fig.~\ref{fig:width}(a,b) give a selected rate ratio of \(0.90805\pm0.00014\) from a paired jackknife. For the fits we use 64 signal and 16 background blocks. We fit the log rates by cubics over \(m_{\rm ref}\pm8\GeV\) and profile \(\beta\) over \([0.2,2.5]\). The same 64 experiments at \(m_{\rm ref}\), nominal width and \(\beta=1\) enter both fits.
	
	For the extended and shape fits the standard errors over experiments are \(3.6\) and \(1.1\MeV\), respectively. A paired jackknife over 16 simulation groups at fixed observations gives template errors of \(8.0\) and \(1.0\MeV\). Varying the polynomial degree from two to five preserves both signs but moves the extended shift by more than either statistical error (Sec.~\ref{sec:widthtest}).
	
	\bibliography{refs}
\end{document}